\documentclass[11pt,a4paper]{article}

\usepackage[T1]{fontenc}
\usepackage[utf8]{inputenc}
\usepackage{lmodern}
\usepackage[margin=27mm]{geometry}
\usepackage{amsmath,amssymb,amsthm,mathtools}
\usepackage{microtype}
\usepackage{graphicx,booktabs,enumitem,placeins,needspace}
\usepackage[authoryear,round]{natbib}
\usepackage[hidelinks]{hyperref}
\hypersetup{
  pdftitle={A formulation of missing data models in two distribution spaces},
  pdfauthor={Alexandre B. Simas, Jonas Wallin, Zhen Xiong}
}

\theoremstyle{plain}
\newtheorem{theorem}{Theorem}
\newtheorem{proposition}{Proposition}
\newtheorem{lemma}{Lemma}
\newtheorem{corollary}{Corollary}
\theoremstyle{definition}
\newtheorem{definition}{Definition}
\newtheorem{assumption}{Assumption}
\newtheorem{example}{Example}
\theoremstyle{remark}

\DeclareMathOperator{\obs}{obs}
\DeclareMathOperator{\mis}{mis}
\newcommand{\ind}{\mathbf{1}}
\newcommand{\T}{\mathrm{T}}

\newenvironment{keywords}
  {\par\smallskip\noindent\small\textbf{Keywords.}\enspace}
  {\par\medskip}

\title{\bfseries A formulation of missing data models\\
       in two distribution spaces}
\author{%
  Alexandre B. Simas\textsuperscript{1}\thanks{The authors are listed in alphabetical order by surname.}
  \quad Jonas Wallin\textsuperscript{2}
  \quad Zhen Xiong\textsuperscript{2}\thanks{Corresponding author.}\\[0.6em]
  \small\textsuperscript{1}Statistics Program, King Abdullah University of Science and Technology\\
  \small\textsuperscript{2}Department of Statistics, Lund University\\[0.4em]
  \footnotesize\href{mailto:alexandre.simas@kaust.edu.sa}{\texttt{alexandre.simas@kaust.edu.sa}}
  \quad\href{mailto:jonas.wallin@stat.lu.se}{\texttt{jonas.wallin@stat.lu.se}}
  \quad\href{mailto:zhen.xiong@stat.lu.se}{\texttt{zhen.xiong@stat.lu.se}}
}
\date{}

\begin{document}
\maketitle

\begin{abstract}
We study missing-data models within a framework
of two distribution spaces: the full-data and observed-data
distribution spaces, both on fixed finite state spaces.
The observation map linking these spaces characterizes
the observable implications of full-data models through
its images and the compatible full-data distributions
through its preimages.
We characterize testability through the closure of
the observable image and give conditions for uniform
asymptotic level control of likelihood-ratio tests.
Under additional conditions, these tests attain the
optimal separation rate \(n^{-1/2}\) in total variation
while controlling both type I and type II errors.
We exploit the convexity of observation preimages to
select full-data distributions through convex optimization,
either jointly or one missingness pattern at a time.
Under correct specification and regularity conditions,
refitting the model to smaller bootstrap samples yields
confidence sets that simultaneously cover all compatible
full-data distributions within the model with probability
approaching the nominal confidence level for each fixed
true observed-data law. The construction also provides
simultaneous inference for functional ranges and
identifying selections.
We illustrate the framework using PISA data.
\end{abstract}


\section{Introduction}
\label{sec:introduction}
The fundamental difficulty with missing data is that uncertainty about the true data-generating
distribution can remain even when the observed data distribution is known exactly. Different
data-generating distributions can produce the same observed data distribution, so this uncertainty
need not disappear as the sample size increases.

Let \(X=(X_1,\ldots,X_d)\) denote the variables that would ideally be observed, and let
\(Z=(Z_1,\ldots,Z_d)\) denote their missingness indicators, with \(Z_j=1\) if \(X_j\) is observed
and \(Z_j=0\) otherwise. We call the joint distribution of \((X,Z)\) the full data distribution, and
the joint distribution of \(Z\) and the corresponding observed components of \(X\) the observed
data distribution. This raises two basic questions.
\begin{enumerate}
\renewcommand{\labelenumi}{(\roman{enumi})}
\item If restrictions are imposed on the full data distribution, for example through assumptions on
the missingness mechanism, which observed data distributions can arise?
\item Given an observed data distribution, which full data distributions could have generated it?
\end{enumerate}
These questions underlie central problems in missing data analysis, including testability, model
comparison, identification, and sensitivity analysis.

We assume throughout that \(X\) takes values in a fixed finite state
space. Let \(\mathcal R\) denote the set of all joint distributions of
\((X,Z)\), and let \(\mathcal O\) denote the set of all observed-data
distributions. The observation map \(T:\mathcal R\to\mathcal O\) sends
each full-data law \(p\) to its observed-data law by summing over the
possible values of the missing components in each pattern.

Question~(i) asks what restrictions a full-data model
\(\mathcal M\subseteq\mathcal R\) imposes on the observed law.
The model permits exactly the laws in its image
\(T(\mathcal M)=\{T(p):p\in\mathcal M\}\). 
Question~(ii) concerns identification. Given the observed law
\(o\in\mathcal O\), the possible full-data laws form its preimage
\(T^{-1}(o)=\{p\in\mathcal R:T(p)=o\}\). Under the model
\(\mathcal M\), the possibilities are those in \(T^{-1}(o)\cap\mathcal M\).
The two questions are linked by
\[
o\in T(\mathcal M)
\quad\Longleftrightarrow\quad
T^{-1}(o)\cap\mathcal M\neq\varnothing.
\]

The two questions (i-ii) and elements of this two-space formulation are already present
in studies of different missing-data models from various
perspectives. \citet{berrett2023optimal} characterize the
exact observable implications of missing completely at random (MCAR), providing a basis
for testing this hypothesis. In contrast, missing always
at random (MAAR) imposes no restrictions on the observed-data
distribution in the finite setting
\citep{gill1997coarsening}, while
\citet{cator2004testability} examines the testability of
coarsening at random under more general observation schemes.
Missing not at random (MNAR) can impose testable restrictions
on the observed-data distribution, for example outcome-independent MNAR \citep{sjolander2025testable}.
The observational equivalence of missing at random (MAR) and MNAR
models illustrates the limits of what can be distinguished
from observed data \citep{molenberghs2008every}.
Testable implications have also been investigated using
causal directed acyclic graphs to describe missingness
mechanisms \citep{mohan2014testability,nabi2023testability}.
For identification, previous work has developed
nonparametrically saturated and sequential identifying
models
\citep{robins_nps,sadinle2017itemwise,
sadinle2018sequential,sadinle2019sequentially}.
\citet{chen2022pattern} develops identifying restrictions
using graphs of missingness patterns, rather than causal
graphs. In contrast, full-data identification under causal
graphical models has been studied by
\citet{nabi2020full,tikka2024full}.
\citet{mohan2021graphical} considers both identification
and testability using causal graphical models.

These studies highlight two distinct roles of missingness
assumptions: restricting the distributions that can be
observed and restricting the full-data distributions
compatible with an observed-data law. Our aim is to
exploit this distinction and the mathematical structures
of the two distribution spaces to develop statistical
methods that apply across missing-data models.
The geometry of the observable image provides a basis
for constructing and calibrating tests, while the
convexity of observation preimages provides a basis
for constructing identifying assumptions through
optimization. Linking the two spaces further allows
us to account for sampling uncertainty in the
observed-data distribution while retaining the
uncertainty about the full-data distribution that
remains even when the observed-data law is known.

Section~\ref{sec:framework} defines the two distribution spaces and
the observation map. Section~\ref{sec:observable-content} studies testability
and likelihood-ratio testing. Section~\ref{sec:NPS_convex} develops
convex selection methods for identification.
Section~\ref{sec:preimage-confidence} constructs confidence sets for compatible
full-data distributions and develops simultaneous
inference for functional ranges and identifying
selections. Section~\ref{sec:pisa-application} illustrates the methods
using PISA data.

\section{Full and observed data spaces}
\label{sec:framework}

Let \(X=(X_1,\ldots,X_d)\) take values in the finite product space
\(\mathcal X=\mathcal X_1\times\cdots\times\mathcal X_d\), and let
\(Z=(Z_1,\ldots,Z_d)\) take values in
\(\mathcal Z\subseteq\{0,1\}^d\), where \(Z_j=1\) indicates that
\(X_j\) is observed. For a missingness pattern \(Z\), define the random
index sets
\(\operatorname{obs}(Z)=\{j:Z_j=1\}\) and
\(\operatorname{mis}(Z)=\{j:Z_j=0\}\), and let
\(X_{\operatorname{obs}(Z)}\) and \(X_{\operatorname{mis}(Z)}\) denote
the corresponding subvectors of \(X\). We denote the observed-data
variable by
\(
Y=(X_{\operatorname{obs}(Z)},Z).
\)
We use \(Y\) when referring to the observation as a single random
variable, and \((X_{\operatorname{obs}(Z)},Z)\) when its component
structure is relevant. When \((X,Z)=(x,z)\), write
\(\operatorname{obs}(z)=\{j:z_j=1\}\) and
\(\operatorname{mis}(z)=\{j:z_j=0\}\), with corresponding subvectors
\(x_{\operatorname{obs}(z)}\) and \(x_{\operatorname{mis}(z)}\). The
corresponding value of \(Y\) is
\(y=(x_{\operatorname{obs}(z)},z)\), where
\(x_{\operatorname{obs}(z)}\in
\mathcal X_{\operatorname{obs}(z)}
=\prod_{j\in\operatorname{obs}(z)}\mathcal X_j\) and
\(x_{\operatorname{mis}(z)}\in
\mathcal X_{\operatorname{mis}(z)}
=\prod_{j\in\operatorname{mis}(z)}\mathcal X_j\).
Because different missingness patterns reveal different components of
\(X\), \(Y\) takes values in
\(
\mathcal Y
=
\bigcup_{z\in\mathcal Z}
\left(
\mathcal X_{\operatorname{obs}(z)}\times\{z\}
\right).
\)
When no component is observed, we use \(\varnothing\) to denote the
empty observed value.

Let \(\mathcal R\) denote the space of all joint
distributions \(p\) on \(\mathcal X\times\mathcal Z\),
and let \(\mathcal O\) denote the space of all
observed-data distributions \(o\) on \(\mathcal Y\).
The two spaces are linked by the following map.

\begin{definition}
\label{def:observation-map}
The observation map is the marginalization map
\(T:\mathcal R\to\mathcal O\) defined, for every \(p\in\mathcal R\),
\(z\in\mathcal Z\), and
\(x_{\operatorname{obs}(z)}\in\mathcal X_{\operatorname{obs}(z)}\), by
\[
T(p)\bigl(x_{\operatorname{obs}(z)},z\bigr)
=
\sum_{x_{\operatorname{mis}(z)}\in\mathcal X_{\operatorname{mis}(z)}}
p(x,z),
\]
where the components \(x_{\operatorname{obs}(z)}\) are held fixed in the sum. We use the convention
\(\mathcal X_{\varnothing}=\{\varnothing\}\).
\end{definition}
\begin{example}
\label{ex:observation-map-two-variables}
To illustrate the marginalization map, for $d=2$, the patterns $11$, $10$, $01$, 
and $00$ reveal respectively both variables, 
only $X_1$, only $X_2$, and neither variable. 
The observation map returns $T(p)\bigl(x_1,x_2,11\bigr)=p(x_1,x_2,11)$ for complete cases, $T(p)\bigl(x_1,10\bigr)=\sum_{x_2}p(x_1,x_2,10)$ and 
$T(p)\bigl(x_2,01\bigr)=\sum_{x_1}p(x_1,x_2,01)$ for partial cases,
 and $T(p)\bigl(00\bigr)=p_Z(00)$ when neither value is observed. 
\end{example}
A missingness model is a nonempty class \(\mathcal M\subseteq\mathcal R\)
of full-data laws. For example, missing completely at random requires
the study variables \(X\) to be independent of their observation
indicators \(Z\), giving
\(\mathcal M_{\mathrm{MCAR}}=\{p\in\mathcal R:X\perp Z\text{ under }p\}\).
Throughout, \(\subseteq\) allows equality and \(\subset\) denotes strict
inclusion.

\section{Observable implications and testability}
\label{sec:observable-content}

\subsection{Observable implications and observational saturation}
\label{subsec:observable-nulls}
The first basic question concerns the observable implications of a
missingness assumption \(\mathcal M\subseteq\mathcal R\), or equivalently,
the characterization of its image \(T(\mathcal M)\subseteq\mathcal O\). This is central to testing. Ideally, we would
like to test
\[
H_0:p\in\mathcal M
\qquad\text{against}\qquad
H_1:p\notin\mathcal M.
\]
However, the observed data depend on \(p\) only through \(o=T(p)\).
Thus, a test of \(\mathcal M\) based on the observed data concerns
whether \(o\in T(\mathcal M)\), not whether the underlying full-data
distribution \(p\) belongs to \(\mathcal M\). The corresponding null hypothesis
in \(\mathcal O\) is
\(H_0^{\mathcal O}:o\in T(\mathcal M)\), which we call the
exact observable null.

Viewed in \(\mathcal R\), the exact observable null corresponds to
\(
\operatorname{sat}_T(\mathcal M)
=
T^{-1}\bigl(T(\mathcal M)\bigr).
\)
This set contains \(\mathcal M\) and may be strictly larger, since a
full-data distribution outside \(\mathcal M\) may induce the same
observed-data distribution as one in \(\mathcal M\).
We call \(\operatorname{sat}_T(\mathcal M)\) the
\emph{observational saturation} of \(\mathcal M\).
This concept is closely related to observational equivalence
in \citet{sadinle2019sequentially}, under which two full-data
distributions are observationally equivalent if they induce
the same observed-data distribution.
For MCAR, \citet{berrett2023optimal} illustrate that a non-MCAR
distribution can be observationally indistinguishable from an
MCAR distribution.
Example~\ref{ex:mcar-observational-saturation} illustrates
this phenomenon in a finite state space.

\begin{example}
\label{ex:mcar-observational-saturation}
Let \(d=1\), let \(X\in\{0,1\}\), and let \(Z=1\) indicate that
\(X\) is observed. Consider the two full-data distributions with joint
probabilities
\[
\setlength{\arraycolsep}{6pt}
\begin{array}{ccccc}
 & \multicolumn{2}{c}{Z=1} & \multicolumn{2}{c}{Z=0}\\
 & X=0 & X=1 & X=0 & X=1\\
\hline
p' & 1/4 & 1/4 & 1/4 & 1/4\\
p & 1/4 & 1/4 & 0 & 1/2
\end{array}
\]
Under \(p'\), \(X\) and \(Z\) are independent, so \(p'\) is MCAR.
Under \(p\), \(X\) and \(Z\) are not independent, hence not
MCAR. The possible observed outcomes are \((X=0,Z=1)\),
\((X=1,Z=1)\), and \((X = \varnothing,Z=0)\).
Both \(T(p)\) and \(T(p')\) assign probabilities
\(1/4\), \(1/4\), and \(1/2\), respectively, to these
outcomes. Thus \(T(p)=T(p')\). Consequently,
\(
p\in
\operatorname{sat}_T(\mathcal M_{\mathrm{MCAR}})
\setminus
\mathcal M_{\mathrm{MCAR}}.
\)
\end{example}

For MCAR, the observable implications can be characterized through
compatibility, as studied by \citet{berrett2023optimal}.
In our formulation, given \(o\in\mathcal O\), let \(o_Z\) denote
its marginal distribution of \(Z\). The conditional distributions
under the different missingness patterns are compatible if there
exists a common distribution \(p_X\) on \(\mathcal X\) such that
\[
o(x_{\operatorname{obs}(z)}\mid Z=z)
=
\sum_{x_{\operatorname{mis}(z)}\in
      \mathcal X_{\operatorname{mis}(z)}}p_X(x)
\]
for every \(z\) with \(o_Z(z)>0\) and every
\(x_{\operatorname{obs}(z)}\). Let
\(\mathcal C_{\mathrm{comp}}\subseteq\mathcal O\) denote the set of
observed-data distributions satisfying this condition.
For an MCAR distribution \(p(x,z)=p_X(x)p_Z(z)\),
the equality \(T(p)=o\) holds if and only if
\(p_Z=o_Z\) and \(p_X\) satisfies the compatibility
condition above. Hence
\(
T(\mathcal M_{\mathrm{MCAR}})
=
\mathcal C_{\mathrm{comp}}.
\)
The enlarged null in Proposition~1 of \citet{berrett2023optimal}
is then precisely the observational saturation
\(
\operatorname{sat}_T(\mathcal M_{\mathrm{MCAR}})
=
T^{-1}(\mathcal C_{\mathrm{comp}}).
\)

We consider tests of the full-data null \(H_0:p\in\mathcal M\)
based on the observed data. Let \(Y_1,\ldots,Y_n\) be independent
observations. Under a full-data distribution \(p\in\mathcal R\), each
\(Y_i\) has distribution \(o=T(p)\), and we write \(o^{\otimes n}\)
for their joint distribution. A randomized test is a function
\(\phi:\mathcal Y^n\to[0,1]\). Given observations
\((y_1,\ldots,y_n)\), the null is rejected with probability
\(\phi(y_1,\ldots,y_n)\); a nonrandomized test takes values only in
\(\{0,1\}\). Under an observed-data distribution \(o\), the rejection
probability is \(E_{o^{\otimes n}}[\phi]\).

For a prescribed \(\alpha\in(0,1)\), the test has level at most
\(\alpha\) for \(H_0:p\in\mathcal M\) if
\[
\sup_{p\in\mathcal M}
E_{T(p)^{\otimes n}}[\phi]
\leq\alpha.
\]
Because this rejection probability depends on \(p\) only through
\(T(p)\), the same condition can be expressed over the exact observable
null \(T(\mathcal M)\). Let \(\overline{T(\mathcal M)}\) denote the closure of
\(T(\mathcal M)\) in \(\mathcal O\) under the Euclidean
topology. The following proposition shows that the supremum
of the rejection probability is the same over
\(\mathcal M\), \(T(\mathcal M)\),
\(\overline{T(\mathcal M)}\), and
\(\operatorname{sat}_T(\mathcal M)\).
The proof is given in Appendix A.1.

\begin{proposition}
\label{prop:observable-null}
For every nonempty mechanism \(\mathcal M\subseteq\mathcal R\),
every \(n\geq1\), and every randomized test
\(\phi:\mathcal Y^n\to[0,1]\),
\begin{align*}
    \sup_{p\in\mathcal M}
    E_{T(p)^{\otimes n}}[\phi]
    =
    \sup_{o\in T(\mathcal M)}
    E_{o^{\otimes n}}[\phi] 
    =
    \sup_{o\in\overline{T(\mathcal M)}}
    E_{o^{\otimes n}}[\phi] 
    =
    \sup_{p\in\operatorname{sat}_T(\mathcal M)}
    E_{T(p)^{\otimes n}}[\phi].
\end{align*}
\end{proposition}

In practice, the exact observable null \(T(\mathcal M)\)
may be difficult to characterize or use directly.
A test may instead be based on a larger null
\(\mathcal N\subseteq\mathcal O\) containing \(T(\mathcal M)\).
A test with level at most \(\alpha\) over \(\mathcal N\)
retains this level over \(T(\mathcal M)\).
However, its rejection probability is also at most
\(\alpha\) for alternatives in
\(\mathcal N\setminus\overline{T(\mathcal M)}\),
even though such alternatives can be consistently
distinguished from the exact observable null, as shown
in Section~\ref{subsec:testability}.

MCAR provides several examples of such enlarged nulls.
Compatibility implies that the joint distributions of
variables observed under two missingness patterns agree.
For two distinct patterns \(z,z'\) with \(o_Z(z)>0\)
and \(o_Z(z')>0\), let
\(J=\operatorname{obs}(z)\cap\operatorname{obs}(z')\).
Consistency requires
\[
o(x_J\mid Z=z)=o(x_J\mid Z=z')
\]
for every \(x_J\).
Let \(\mathcal C_{\mathrm{cons}}\subseteq\mathcal O\)
denote the set satisfying these restrictions for all
such pairs of patterns.
For numerically valued variables, a weaker requirement
is equality of the conditional means
\(E_o(X_j\mid Z=z)=E_o(X_j\mid Z=z')\)
for every \(j\in J\) and every such pair.
Let \(\mathcal C_{\mathrm{mean}}\subseteq\mathcal O\)
denote the corresponding set. We have
\[
\mathcal C_{\mathrm{comp}}
\subseteq\mathcal C_{\mathrm{cons}}
\subseteq\mathcal C_{\mathrm{mean}},
\]
and both inclusions can be strict.
MCAR tests based on consistency restrictions include
\citet{li2015nonparametric} and \citet{spohn2025pklm},
while mean restrictions underlie procedures such as
\citet{little1988test}.
\citet{bordino2025tests} use another enlarged null
based on covariance compatibility.
These approaches exploit necessary observable
implications of MCAR without requiring full compatibility. 

\subsection{Testability}
\label{subsec:testability}

Proposition~\ref{prop:observable-null} shows that no
\(o\in\overline{T(\mathcal M)}\) can be consistently distinguished from
\(T(\mathcal M)\) by tests with level at most \(\alpha\).
The following theorem completes this characterization by showing that
every \(o_0\notin\overline{T(\mathcal M)}\) can be consistently
distinguished from \(T(\mathcal M)\) by such tests.
Its proof can be found in Appendix A.2.

\begin{theorem}
\label{thm:testability}
Let \(\mathcal M\subseteq\mathcal R\) be nonempty, and fix
\(o_0\in\mathcal O\) and \(\alpha\in(0,1)\). Then
\(o_0\notin\overline{T(\mathcal M)}\) if and only if there exists a
sequence of randomized tests \(\phi_n:\mathcal Y^n\to[0,1]\) such that
\(\sup_{o\in T(\mathcal M)}E_{o^{\otimes n}}[\phi_n]\leq\alpha\) for every
\(n\), and \(E_{o_0^{\otimes n}}[\phi_n]\to1\).
\end{theorem}

Theorem~\ref{thm:testability} motivates the following
definition of testability for a missingness assumption.

\begin{definition}
\label{def:testability}
A mechanism \(\mathcal M\subseteq\mathcal R\) is testable if
\(
\overline{T(\mathcal M)}\subset\mathcal O.
\)
\end{definition}

\subsection{Testability of common missingness assumptions}
\label{subsec:testability-examples}

We next examine the testability of MCAR, MAAR, and
outcome-independent MNAR under Definition~\ref{def:testability}.
We then consider nonparametrically saturated classes, which provide a
direct link between testability and the identification question~(ii)
introduced in Section~\ref{sec:introduction}.

\noindent\textit{Missing completely at random.}
For MCAR, the following proposition characterizes
testability in terms of the overlap between the sets
of variables observed under different missingness
patterns. Its proof is in Appendix A.3.

\begin{proposition}
\label{prop:mcar-testability}
Suppose that \(|\mathcal X_j|\geq2\) for every \(j\). Then
\(\mathcal M_{\mathrm{MCAR}}\) is testable if and only if there exist
distinct \(z,z'\in\mathcal Z\) such that
\(
\operatorname{obs}(z)\cap\operatorname{obs}(z')\neq\varnothing.
\)
\end{proposition}

In particular, if \(d\geq2\) and
\(\mathcal Z=\{0,1\}^d\), Proposition~\ref{prop:mcar-testability}
implies that MCAR is testable.

\medskip
\noindent\textit{Missing always at random (MAAR).}
Under MAAR \citep{mealli2015clarifying}, the probability
of each missingness pattern depends only on the values
observed under that pattern.
This condition is called everywhere MAR by
\citet[Definition~2]{seaman2013meant}, whereas realized
MAR concerns only the realized pattern and observed values.

In our formulation, MAAR is a restriction on the joint
distribution \(p\) of \((X,Z)\). Since \(p\) determines
the conditional distribution of \(Z\) given \(X=x\)
only when \(p_X(x)>0\), we require the condition only
at these values of \(x\).
Formally, we say that \(p\in\mathcal R\) satisfies MAAR
if, for every \(z\in\mathcal Z\), there exists a function
\(\lambda_z:\mathcal X_{\operatorname{obs}(z)}\to[0,1]\)
such that
\[
p(Z=z\mid X=x)
=\lambda_z(x_{\operatorname{obs}(z)})
\]
for every \(x\in\mathcal X\) with \(p_X(x)>0\).
The class of full-data distributions satisfying this
condition is denoted by \(\mathcal M_{\mathrm{MAAR}}\).

Despite this restriction in \(\mathcal R\), MAAR imposes no
restriction on \(\mathcal O\). In the finite setting,
the ``CAR is everything'' result of
\citet[Section~2]{gill1997coarsening} implies that, for every
\(o\in\mathcal O\), there exists
\(p\in\mathcal M_{\mathrm{MAAR}}\) such that \(T(p)=o\). Hence
\[
T(\mathcal M_{\mathrm{MAAR}})=\mathcal O.
\]
This answers Question~(i): MAAR excludes no observed data distribution and
is not testable.
A direct proof in the present formulation is given in Appendix~A.4.
The connection with coarsening at random (CAR) follows from the definition. An observation
\((x_{\operatorname{obs}(z)},z)\) identifies the set
\(\{x'\in\mathcal X:x'_{\operatorname{obs}(z)}=x_{\operatorname{obs}(z)}\}\), and the MAAR condition requires \(p(Z=z\mid X=x')\) to be
constant over all \(x'\) in this set with \(p_X(x')>0\).
This is the CAR condition restricted to the support
of \(p_X\).

\medskip

\noindent\textit{Outcome-independent missing not at random.}
Outcome-independent MNAR can impose testable restrictions.
Following \citet{sjolander2025testable}, take \(d\geq2\), let \(X_1\)
be a categorical outcome, and write
\(X_{-1}=(X_2,\ldots,X_d)\) for the categorical covariates and
\(Z_{-1}=(Z_2,\ldots,Z_d)\) for their observation indicators.
Let \(\mathcal Z\subseteq\{1\}\times\{0,1\}^{d-1}\),
so that \(X_1\) is always observed.
The strong outcome-independent (OI) MNAR class is
\begin{equation}
\mathcal M_{\mathrm{OI}}
=
\left\{
p\in\mathcal R:
X_1\perp Z_{-1}\mid X_{-1}\text{ under }p
\right\}.
\label{eq:oi-class}
\end{equation}
\citet[Theorems~1(i) and~2(i)]{sjolander2025testable} characterize
the observable implications of this restriction.
Their weak outcome-independence condition replaces \(Z_{-1}\)
with the indicator that \(Z_2=\cdots=Z_d=1\).
The strong and weak conditions coincide when \(d=2\).

\begin{example}
\label{ex:oi-testability}
Take \(d=2\), \(X_1\in\{0,1,2\}\), \(X_2\in\{0,1\}\), and
\(\mathcal Z=\{(1,1),(1,0)\}\). Then
\(\mathcal M_{\mathrm{OI}}\) requires
\(X_1\perp Z_2\mid X_2\). For a strictly positive observed-data
distribution \(o\), define
\begin{align*}
o^{\mathrm{com}}_{X_1\mid X_2}(x\mid k)
&=o(X_1=x\mid X_2=k,Z_2=1),\\
o^{\mathrm{mis}}_{X_1}(x)
&=o(X_1=x\mid Z_2=0),
\end{align*}
for \(k\in\{0,1\}\) and \(x\in\{0,1,2\}\).
Here \(\mathrm{com}\) denotes complete cases, while \(\mathrm{mis}\)
denotes cases with \(X_2\) missing. Then
\(o\in T(\mathcal M_{\mathrm{OI}})\) if and only if there exists
\(\lambda\in[0,1]\) such that
\[
o^{\mathrm{mis}}_{X_1}(x)
=(1-\lambda)o^{\mathrm{com}}_{X_1\mid X_2}(x\mid0)
+\lambda o^{\mathrm{com}}_{X_1\mid X_2}(x\mid1)
\]
for every \(x\in\{0,1,2\}\).
For any \(p\in\mathcal M_{\mathrm{OI}}\) with \(T(p)=o\),
the value \(\lambda=p(X_2=1\mid Z_2=0)\) satisfies
the mixture equality above.

Consider an observed-data distribution \(o\) specified by
the following probability vectors, ordered by \(x=0,1,2\):
\begin{align*}
o^{\mathrm{com}}_{X_1\mid X_2}(\cdot\mid0)
&=o^{\mathrm{com}}_{X_1\mid X_2}(\cdot\mid1)
=(1/3,1/3,1/3),\\
o^{\mathrm{mis}}_{X_1}(\cdot)
&=(1/2,1/4,1/4),
\end{align*}
together with
\(o(X_2=k,Z_2=1)=1/4\) for \(k=0,1\) and
\(o(Z_2=0)=1/2\).
These probabilities define a strictly positive
observed-data distribution. Since both complete-case
conditional distributions equal \((1/3,1/3,1/3)\),
no \(\lambda\in[0,1]\) can satisfy the
mixture equality. Therefore,
\(o\notin T(\mathcal M_{\mathrm{OI}})\).
\end{example}

For Question~(i), Example~\ref{ex:oi-testability} shows that
\(T(\mathcal M_{\mathrm{OI}})\) is a proper subset of
\(\mathcal O\) in this setting. Moreover,
\(\mathcal M_{\mathrm{OI}}\) is closed in the compact space
\(\mathcal R\), hence compact. By continuity of \(T\),
\(T(\mathcal M_{\mathrm{OI}})\) is also compact and hence closed.
Therefore,
\[
\overline{T(\mathcal M_{\mathrm{OI}})}
=
T(\mathcal M_{\mathrm{OI}})
\subset
\mathcal O.
\]
Thus \(\mathcal M_{\mathrm{OI}}\) is testable in this setting by
Definition~\ref{def:testability}.
Section~\ref{sec:pisa-application} tests \(\mathcal M_{\mathrm{OI}}\) using real world data.

\medskip

\noindent\textit{Nonparametric saturation and identification.}
Let \(\mathcal O_0\subseteq\mathcal O\) denote the set of
observed-data distributions for which a full-data distribution
is to be selected. A class \(\mathcal A\subseteq\mathcal R\)
is \emph{nonparametrically saturated} (NPS) over
\(\mathcal O_0\) \citep{robins_nps} if
\[
\left|T^{-1}(o)\cap\mathcal A\right|=1
\qquad\text{for every }o\in\mathcal O_0.
\]
This implies \(\mathcal O_0\subseteq T(\mathcal A)\).
If \(\mathcal O_0=\mathcal O\), then
\(T(\mathcal A)=\mathcal O\).
More generally, if \(\mathcal O_0\) is dense in \(\mathcal O\),
then \(\overline{T(\mathcal A)}=\mathcal O\).
In either case, \(\mathcal A\) is not testable.

For a selection procedure \(A\), we write
\(p^{A,o}\in T^{-1}(o)\) for the full-data distribution
selected by \(A\) for \(o\), with joint probabilities
\(p^{A,o}(x,z)\). Subscripts of \(p^{A,o}\) denote
marginal and conditional distributions.

\begin{example}
\label{ex:nps-itemwise}
Take \(\mathcal O_0=\mathcal O_+\), the dense set of strictly positive
observed-data distributions,
\[
\mathcal O_+
=
\{o\in\mathcal O:o(y)>0\text{ for every }y\in\mathcal Y\}.
\]
When \((1,\ldots,1)\in\mathcal Z\), the construction of
\citet[Theorems~1 and~2]{sadinle2017itemwise} assigns each
\(o\in\mathcal O_+\) a distribution
\(p^{\mathrm{SR},o}\in T^{-1}(o)\) satisfying itemwise conditionally
independent nonresponse:
\[
X_j\perp Z_j\mid X_{-j},Z_{-j},
\qquad j=1,\ldots,d.
\]
Here \(X_{-j}\) and \(Z_{-j}\) omit the \(j\)th components. The class \(\{p^{\mathrm{SR},o}:o\in\mathcal O_+\}\)
is NPS over \(\mathcal O_+\), with
\[
T\bigl(\{p^{\mathrm{SR},o}:o\in\mathcal O_+\}\bigr)
=\mathcal O_+.
\]
Since \(\mathcal O_+\) is dense in \(\mathcal O\),
this class is not testable by
Definition~\ref{def:testability}.
\end{example}

Section~\ref{sec:NPS_convex} studies such NPS constructions, including the no self-censoring construction \citep{sadinle2017itemwise} and pattern graphs \citep{chen2022pattern} in Section~\ref{sec:existing-convex}.

\subsection{Likelihood-ratio limits for constrained observable models}
\label{sec:constrained-lrt}

By Proposition~\ref{prop:observable-null}, replacing the
exact observable null \(T(\mathcal M)\) by its closure
\(\overline{T(\mathcal M)}\) does not change the level
of any test. We use the likelihood-ratio statistic to
measure the discrepancy between the empirical observed-data
distribution and \(\overline{T(\mathcal M)}\).
Because \(\overline{T(\mathcal M)}\) may have boundaries
or singularities, the limiting null distribution of
this statistic need not be chi-square.

To characterize the null limiting distribution of the
likelihood-ratio statistic, we use the tangent-cone theory of
\citet{drton2009likelihood}. Semialgebraic sets satisfy the
Chernoff regularity required by this theory.
Following \citet[Definition~3.1]{drton2009likelihood}, let
\(m\geq1\) be an integer and let \(F,H\) be possibly empty collections
of real polynomials in \(m\) variables, with \(H\) finite.

\begin{definition}
\label{def:semialgebraic}
A set \(S\subseteq\mathbb R^m\) is \emph{basic semialgebraic} if,
for some such collections \(F\) and \(H\), it has the form
\[
\{x\in\mathbb R^m:
f(x)=0\ \text{for all }f\in F,\quad
h(x)>0\ \text{for all }h\in H\}.
\]
A set is \emph{semialgebraic} if it is a finite union of basic
semialgebraic sets.
\end{definition}

Since \(T\) is linear, \(T(\mathcal M)\) is semialgebraic
whenever \(\mathcal M\) is semialgebraic, by the
Tarski--Seidenberg theorem
\citep[Theorem~2.2.1]{bochnak1998real}.
Its closure \(\overline{T(\mathcal M)}\) is also
semialgebraic \citep[Section~3.1]{drton2009likelihood}.
Appendix B.2 establishes the semialgebraicity of
\(\mathcal M_{\mathrm{MCAR}}\) and
\(\mathcal M_{\mathrm{OI}}\).

Let \(K=|\mathcal Y|\geq2\), and enumerate the possible
observed records as \(y_1,\ldots,y_K\).
We represent \(o\in\mathcal O\) by its probability vector
\((o_1,\ldots,o_K)\), where \(o_j=o(y_j)\).
Fix a null law
\(o_\star\in\overline{T(\mathcal M)}\).
To describe how distributions in \(\overline{T(\mathcal M)}\)
can approach \(o_\star\) at first order, we define the
\emph{tangent cone}
\[
\operatorname{Tan}(\overline{T(\mathcal M)},o_\star)
=
\left\{
\tau:\ \exists\,o_m\in\overline{T(\mathcal M)},
\ t_m\downarrow0,\quad
\frac{o_m-o_\star}{t_m}\longrightarrow\tau
\right\}.
\]
Here \(o_m\) is a sequence of null distributions approaching \(o_\star\),
\(t_m\downarrow0\) means that the positive numbers \(t_m\) decrease to zero,
and \(\tau\) is the resulting limiting first-order direction.
Since the coordinates of \(o_m\) and \(o_\star\) both sum to one,
every \(\tau\in\operatorname{Tan}(\overline{T(\mathcal M)},o_\star)\)
satisfies \(\sum_j\tau_j=0\). Hence
\[
\operatorname{Tan}(\overline{T(\mathcal M)},o_\star)
\subseteq
\mathcal H
=
\left\{
\tau\in\mathbb R^K:
\sum_{j=1}^K\tau_j=0
\right\}.
\]
At a smooth point, the tangent cone is the usual linear
tangent space, whereas at a boundary or singular point it
need not be linear. Following
\citet[Definition~2.5]{drton2009likelihood},
\(\overline{T(\mathcal M)}\) is \emph{Chernoff-regular}
at \(o_\star\) if, for every
\(\tau\in\operatorname{Tan}(\overline{T(\mathcal M)},o_\star)\),
there exist \(\varepsilon>0\) and a path
\(\gamma:[0,\varepsilon)\to\overline{T(\mathcal M)}\)
with \(\gamma(0)=o_\star\) such that
\[
\frac{\gamma(t)-o_\star}{t}\longrightarrow\tau
\qquad\text{as }t\downarrow0.
\]
Every semialgebraic set is Chernoff-regular
\citep[Lemma~3.3]{drton2009likelihood}.

We write the empirical distribution of the observations \(Y_1,\ldots,Y_n\) as
\(\widehat o_n=(\widehat o_{n,1},\ldots,\widehat o_{n,K})\), where
\(\widehat o_{n,j}=n^{-1}\sum_{i=1}^n\ind\{Y_i=y_j\}\).
For \(o',o\in\mathcal O\), define the Kullback--Leibler divergence by
\[
D_{\mathrm{KL}}(o'\Vert o)=\sum_{j=1}^K o'_j\log(o'_j/o_j),
\]
with the usual conventions that terms with
\(o'_j=0\) are zero and that \(D_{\mathrm{KL}}(o'\Vert o)=+\infty\) if
\(o'_j>0=o_j\) for some \(j\). A constrained maximum likelihood estimator
\(\widetilde o_n\) of the observed-data distribution
is any minimizer of \(D_{\mathrm{KL}}(\widehat o_n\Vert o)\)
over \(o\in\overline{T(\mathcal M)}\).
The following proposition
specializes the tangent-cone likelihood-ratio result of
\citet[Theorem~2.6]{drton2009likelihood} to the multinomial
observed-data model.

\begin{proposition}
\label{prop:constrained-observable-lrt}
Suppose \(\mathcal M\) is nonempty and semialgebraic, and the observations
\(Y_1,\ldots,Y_n\) are independent and identically distributed with law
\(o_\star\in\overline{T(\mathcal M)}\cap\mathcal O_+\).
For each \(n\) and every realization of \(Y_1,\ldots,Y_n\),
at least one minimizer
\[
\widetilde o_n
\in
\arg\min_{o\in\overline{T(\mathcal M)}}
D_{\mathrm{KL}}(\widehat o_n\Vert o)
\]
exists. The minimizer may not be unique, but any choice of
\(\widetilde o_n\) satisfies
\[
\widetilde o_n\longrightarrow o_\star
\qquad\text{almost surely}.
\]
Moreover, define
\(
\Lambda_n(\mathcal M)
=
2n\inf_{p\in\mathcal M}
D_{\mathrm{KL}}\{\widehat o_n\Vert T(p)\}
=
2nD_{\mathrm{KL}}(\widehat o_n\Vert\widetilde o_n).
\)
Then
\[
\Lambda_n(\mathcal M)\xrightarrow[n\to\infty]{d}Q_\star,
\]
where
\(
Q_\star
=
\inf_{\tau\in\operatorname{Tan}(\overline{T(\mathcal M)},o_\star)}
\sum_{j=1}^K\frac{(G_j-\tau_j)^2}{o_{\star,j}},
\)
and \(G=(G_1,\ldots,G_K)\) is a centred Gaussian vector with
covariance matrix
\(\operatorname{diag}(o_\star)-o_\star o_\star^\top\).
\end{proposition}

The proof is in Appendix B.3. 
The limiting distribution in
Proposition~\ref{prop:constrained-observable-lrt}
may change discontinuously with \(o_\star\) at boundary
or singular points \citep{drton2009likelihood}.
Consistency of \(\widetilde o_n\) alone does not
justify plug-in calibration.
Following \citet[Section~4.2]{drton2009likelihood},
we instead obtain an upper bound on \(Q_\star\) by
restricting the minimization in its definition to a
linear subspace of the tangent cone.
This upper bound has a chi-square distribution whose
degrees of freedom depend only on the dimension of
the subspace. A common subspace dimension at every
\(o_\star\in\overline{T(\mathcal M)}\cap\mathcal O_+\)
allows calibration using a single reference
distribution.
Assumption~\ref{ass:observable-tangent-subspace}
formalizes this requirement, and
Corollary~\ref{cor:observable-chi-square-bound}
establishes the resulting conservative calibration.

\begin{assumption}[Linear subspace in the tangent cone]
\label{ass:observable-tangent-subspace}
For a fixed integer \(0\leq\ell<K-1\), every
\(o_\star\in\overline{T(\mathcal M)}\cap\mathcal O_+\)
admits an \(\ell\)-dimensional linear subspace
\(L_\star\subseteq
\operatorname{Tan}(\overline{T(\mathcal M)},o_\star)\).
\end{assumption}

\begin{corollary}
\label{cor:observable-chi-square-bound}
Under the conditions of
Proposition~\ref{prop:constrained-observable-lrt} and
Assumption~\ref{ass:observable-tangent-subspace},
the law of \(Q_\star\) is stochastically dominated by
\(\chi^2_{K-1-\ell}\).
For \(0<\alpha<1\), let \(c_{\alpha,\ell}\) denote the
\((1-\alpha)\)-quantile of \(\chi^2_{K-1-\ell}\).
Then, for every
\(o_\star\in\overline{T(\mathcal M)}\cap\mathcal O_+\),
\[
\limsup_{n\to\infty}
P_{o_\star^{\otimes n}}
\{\Lambda_n(\mathcal M)>c_{\alpha,\ell}\}
\leq\alpha.
\]
\end{corollary}

The proof is given in Appendix B.4. For MCAR and strong OI MNAR, the following lemma gives dimensions of linear
subspaces satisfying Assumption~\ref{ass:observable-tangent-subspace},
which can be used in Corollary~\ref{cor:observable-chi-square-bound}
provided the chosen dimension satisfies \(\ell<K-1\).

\begin{lemma}[Linear subspaces for MCAR and OI]
\label{lem:mcar-oi-tangent-subspaces}
Let \(A\in\{\mathrm{MCAR},\mathrm{OI}\}\) and \(o_\star\in T(\mathcal M_A)\cap\mathcal O_+\). Then
\(\operatorname{Tan}(T(\mathcal M_A),o_\star)\) contains a linear
subspace of dimension
\(\ell_{\mathrm{MCAR}}=|\mathcal Z|-1\) for MCAR and
\(\ell_{\mathrm{OI}}=K/|\mathcal X_1|-1\) for OI.
If the complete-case pattern \(\mathbf 1=(1,\ldots,1)\)
belongs to \(\mathcal Z\), these dimensions can be
increased to
\[
\ell_{\mathrm{MCAR}}
=|\mathcal Z|+|\mathcal X|-2,
\qquad
\ell_{\mathrm{OI}}
=\frac{K}{|\mathcal X_1|}-1
+|\mathcal X_{-1}|\bigl(|\mathcal X_1|-1\bigr).
\]
\end{lemma}
The proof is given in Appendix B.5.

\subsection{Uniform calibration and minimax separation}
\label{sec:uniform-minimax}

Corollary~\ref{cor:observable-chi-square-bound}
establishes pointwise rather than uniform asymptotic
type I error control. We now study uniform calibration
and minimax separation for a nonempty closed observable
null \(\mathcal C\subseteq\mathcal O\).
For independent and identically distributed observations
\(Y_1,\ldots,Y_n\) with common law \(o\in\mathcal O\), define
\begin{equation}
\Lambda_n(\mathcal C)
=2n\inf_{o'\in\mathcal C}
D_{\mathrm{KL}}(\widehat o_n\Vert o').
\label{eq:face-lrt}
\end{equation}
When \(\mathcal C=\overline{T(\mathcal M)}\),
\(\Lambda_n(\mathcal C)=\Lambda_n(\mathcal M)\) as defined in
Proposition~\ref{prop:constrained-observable-lrt}.


To establish uniform type I error control, we restrict the null
distributions to \(\mathcal C\cap\mathcal K\), where
\(\mathcal K\) is a compact subset of \(\mathcal O_+\).
This ensures that the probabilities of all possible values
of \(Y\) are uniformly bounded away from zero.

\begin{assumption}
\label{ass:uniform-tangent-face}
Let \(\mathcal K\) be a compact convex subset of
\(\mathcal O_+\), with nonempty interior relative to
the affine hull \(\operatorname{aff}(\mathcal O)\)
of \(\mathcal O\), and suppose
\(\mathcal C\cap\mathcal K\ne\varnothing\).
There exist an integer \(0\le\ell<K-1\) and constants
\(\rho,M>0\) such that every
\(o_\star\in\mathcal C\cap\mathcal K\) admits an
\(\ell\)-dimensional linear subspace
\(L_\star\subseteq\mathcal H\) satisfying
\begin{equation}
\operatorname{dist}_2(o_\star+\tau,\mathcal C)
\le M\|\tau\|_2^2,
\qquad \tau\in L_\star,\quad\|\tau\|_2\le\rho,
\label{eq:tangent-face-approximation}
\end{equation}
where \(\operatorname{dist}_2\) denotes Euclidean distance.
\end{assumption}

Condition~\eqref{eq:tangent-face-approximation}
requires more than the inclusion of \(L_\star\) in
the tangent cone. It requires a quadratic approximation
bound that holds uniformly over
\(o_\star\in\mathcal C\cap\mathcal K\).
This stronger local condition permits uniform
asymptotic calibration using the chi-square critical
value \(c_{\alpha,\ell}\) defined in
Corollary~\ref{cor:observable-chi-square-bound}.

\begin{theorem}
\label{thm:uniform-lrt-face}
Under Assumption~\ref{ass:uniform-tangent-face}, for every
\(0<\alpha<1\),
\begin{equation}
\limsup_{n\to\infty}
\sup_{o_\star\in\mathcal C\cap\mathcal K}
o_\star^{\otimes n}
\{\Lambda_n(\mathcal C)>c_{\alpha,\ell}\}
\le\alpha.
\label{eq:uniform-lrt-face}
\end{equation}
\end{theorem}

The proof is in Appendix B.6.
We next study the minimum separation from the null
required to control both type I and type II errors.
For \(o,o'\in\mathcal O\), define total variation
distance and distance to the null by
\[
\rho_{\mathrm{TV}}(o,o')
=\frac12\sum_{j=1}^K|o_j-o'_j|,
\qquad
d(o,\mathcal C)=\inf_{o'\in\mathcal C}
\rho_{\mathrm{TV}}(o,o').
\]
Fix \(0<\alpha,\beta<1\) with \(\alpha+\beta<1\).
Let \(\varepsilon_n^\star\) be the infimum of \(\varepsilon>0\)
for which there exists a test
\(\phi_n:\mathcal Y^n\to[0,1]\) satisfying
\begin{equation}
\sup_{o\in\mathcal C\cap\mathcal K}
E_{o^{\otimes n}}[\phi_n]\le\alpha,
\qquad
\sup_{\substack{o\in\mathcal K\\d(o,\mathcal C)\ge\varepsilon}}
E_{o^{\otimes n}}[1-\phi_n]\le\beta.
\label{eq:minimax-face-risks}
\end{equation}
If no \(o\in\mathcal K\) satisfies
\(d(o,\mathcal C)\ge\varepsilon\), the second supremum
is taken to be zero.
We call \(\varepsilon_n^\star\) the minimax separation
radius. The convexity of \(\mathcal K\) is used to
establish its lower bound.

\begin{corollary}
\label{cor:minimax-face}
Suppose Assumption~\ref{ass:uniform-tangent-face} holds. Assume that
some \(o_\star\in\mathcal C\) lies in the interior of
\(\mathcal K\), relative to \(\operatorname{aff}(\mathcal O)\),
and is a limit of points in \(\mathcal K\setminus\mathcal C\).
Then there exist constants \(0<c_-<c_+<\infty\), independent of
\(n\), such that
\[
c_-n^{-1/2}\le\varepsilon_n^\star\le c_+n^{-1/2}
\]
for all sufficiently large \(n\).
\end{corollary}

The proof is in Appendix B.7.
The likelihood-ratio test with cutoff
\(c_{\alpha/2,\ell}\) attains this rate, where
using \(\alpha/2\) ensures type I error control
at level \(\alpha\) for all sufficiently large \(n\).
Condition~\eqref{eq:tangent-face-approximation}
holds automatically for \(\ell=0\).
Larger admissible values of \(\ell\) yield smaller
critical values without changing the separation rate.

\citet[equation~(9) and Theorem~9]{berrett2023optimal} derive minimax
bounds for MCAR using an incompatibility index, with explicit dependence
on category counts and sample sizes within observation patterns.
Our result concerns a general closed observable null and establishes
the \(n^{-1/2}\) minimax separation rate in total variation for a
fixed observed space, under the conditions of
Corollary~\ref{cor:minimax-face}.



Appendices B.5 and E.2 verify
Condition~\eqref{eq:tangent-face-approximation}
for the linear subspaces constructed in
Lemma~\ref{lem:mcar-oi-tangent-subspaces} for MCAR
and OI, and for the 17-dimensional linear subspaces
constructed for the common-shift model in Section~\ref{sec:pisa-application}.
Theorem~\ref{thm:uniform-lrt-face} and
Corollary~\ref{cor:minimax-face} therefore apply
when their remaining conditions hold.

\section{Identification and the structure of observation preimages}
\label{sec:NPS_convex}

\subsection{Direct convex selection}
\label{sec:convex-construction}

Since \(\mathcal R\) is compact and convex and \(T\)
is linear, each observation preimage \(T^{-1}(o)\)
is compact and convex. We exploit this structure
to address Question (ii) through convex optimization,
with the selection criterion supplying an identifying
assumption.

Direct selection optimizes a criterion jointly over
\(T^{-1}(o)\), while sequential selection constructs
the full-data distribution one missingness pattern
at a time. We illustrate direct selection by minimum
pattern drift and show in Section~\ref{sec:existing-convex}
how the NPS constructions of \citet{sadinle2017itemwise}
and \citet{chen2022pattern} can be viewed as sequential
convex selections.

Let \(\mathcal O_0\subseteq\mathcal O\), and let
\(\Phi:T^{-1}(\mathcal O_0)\to\mathbb R\) be a criterion whose
restriction to \(T^{-1}(o)\) is convex for every
\(o\in\mathcal O_0\). Suppose that, for every \(o\in\mathcal O_0\),
the minimization problem
\(
\min_{p\in T^{-1}(o)}\Phi(p)
\)
has a unique solution, denoted by \(p^{\Phi,o}\). Since
\(T(p^{\Phi,o})=o\), the class
\(
\{p^{\Phi,o}:o\in\mathcal O_0\}
\)
is NPS over \(\mathcal O_0\). If the minimum is attained, strict convexity of
\(\Phi\) on \(T^{-1}(o)\) ensures uniqueness,
but is not necessary.

As an illustration of direct convex selection, we consider choosing a
full-data distribution from \(T^{-1}(o)\) by minimizing differences
between the conditional distributions
\(p_{X\mid Z}(\cdot\mid z)\) across neighbouring missingness patterns.
The criterion is motivated by MCAR, under which
\(p_{X\mid Z}(\cdot\mid z)\) does not depend on \(z\). We call this the \emph{minimum pattern drift}
(MPD) construction.

Fix a strictly positive observed-data distribution
\(o\in\mathcal O_+\).
Let \(G_{\mathrm{MPD}}=(\mathcal Z,E)\) be the
undirected graph with vertex set \(\mathcal Z\)
and an edge between two patterns if and only if
they differ in exactly one coordinate.
We assume that \(G_{\mathrm{MPD}}\) is connected
and that the complete-case pattern \(\mathbf 1\)
belongs to \(\mathcal Z\).
Both conditions hold when \(\mathcal Z=\{0,1\}^d\).

With equal edge weights, define
\begin{equation}
\Phi_{\mathrm{MPD}}(p)
=
\frac12
\sum_{\{z,z'\}\in\mathcal E}
\sum_{x\in\mathcal X}
\left\{
p_{X\mid Z}(x\mid z)
-
p_{X\mid Z}(x\mid z')
\right\}^2.
\label{eq:mpd-criterion}
\end{equation}
For every \(p\in T^{-1}(o)\), we have \(p_Z=o_Z\)
and \(p_{X\mid Z}(x\mid z)=p(x,z)/o_Z(z)\).
Hence \(\Phi_{\mathrm{MPD}}\) is a continuous convex
quadratic function on \(T^{-1}(o)\) and attains its
minimum by compactness.
The complete-case pattern and the connectivity of
\(G_{\mathrm{MPD}}\) ensure strict convexity and
hence uniqueness of the minimizer.

\begin{theorem}
\label{thm:mpd-nps}
Suppose that \(\mathbf 1\in\mathcal Z\) and that
\(G_{\mathrm{MPD}}\) is connected. Then, for every
\(o\in\mathcal O_+\), the minimization problem
$
\min_{p\in T^{-1}(o)}\Phi_{\mathrm{MPD}}(p)
$
has a unique solution, which we denote by \(p^{\mathrm{MPD},o}\).
Consequently, \(\{p^{\mathrm{MPD},o}:o\in\mathcal O_+\}\) is an NPS class over
\(\mathcal O_+\).
\end{theorem}

The proof is given in Appendix C.1.
By connectivity of \(G_{\mathrm{MPD}}\),
\(\Phi_{\mathrm{MPD}}(p)=0\) if and only if
\(X\perp Z\) under \(p\), for every
\(p\in T^{-1}(\mathcal O^+)\).
Hence, by uniqueness in Theorem~\ref{thm:mpd-nps}, if
\(o\in T(\mathcal M_{\mathrm{MCAR}})\cap\mathcal O^+\),
then \(T^{-1}(o)\cap\mathcal M_{\mathrm{MCAR}}
=\{p^{\mathrm{MPD},o}\}\).
Otherwise, for \(o\in\mathcal O^+\),
\(\Phi_{\mathrm{MPD}}(p^{\mathrm{MPD},o})>0\).

\Needspace{9\baselineskip}

The following proposition establishes continuity
of the MPD selection and strong consistency
of its plug-in estimator. The proof is in Appendix C.2.

\begin{proposition}[Continuity and consistency of MPD]
\label{prop:mpd-continuity}
Under the conditions of Theorem~\ref{thm:mpd-nps}, the selection
map
\[
s_{\mathrm{MPD}}:\mathcal O_+\longrightarrow\mathcal R,
\qquad s_{\mathrm{MPD}}(o)=p^{\mathrm{MPD},o},
\]
is continuous. In particular, if \(Y_1,Y_2,\ldots\) are independent
with common observed law \(o_\star\in\mathcal O_+\), then
\[
p^{\mathrm{MPD},\widehat o_n}
\longrightarrow p^{\mathrm{MPD},o_\star}
\qquad\text{almost surely},
\]
where the left-hand side is defined for all sufficiently large \(n\),
almost surely.
\end{proposition}

\subsection{Sequential convex selection}
\label{sec:existing-convex}

Sequential selection exploits the product structure
of the observation preimage. Fix \(o\in\mathcal O\).
For each \(z\in\mathcal Z\), define
\[
\mathcal F_z(o)
=\{p(\cdot,z):p\in T^{-1}(o)\}.
\]
Each \(\mathcal F_z(o)\) is convex, and since \(T\)
acts separately on each missingness pattern,
\(T^{-1}(o)=\prod_{z\in\mathcal Z}\mathcal F_z(o)\).

Sequential selection constructs a full-data distribution
by minimizing a convex criterion over each
\(\mathcal F_z(o)\) in a specified order.
The criterion may depend on earlier selections.
If every step has a unique minimizer for each
\(o\in\mathcal O_0\subseteq\mathcal O\), the resulting
class is NPS over \(\mathcal O_0\).
The constructions of \citet{sadinle2017itemwise}
and \citet{chen2022pattern} can both be represented
in this way, as shown in Appendix C.

A generalized Kullback--Leibler projection provides
one way to carry out each selection.
For \(q\in\mathcal F_z(o)\) and a positive reference
array \(r_z:\mathcal X\to(0,\infty)\), which may
depend on earlier selections, define
\[
D(q\Vert r_z)
=
\sum_{x\in\mathcal X}
\left\{
q(x)\log\frac{q(x)}{r_z(x)}
-q(x)+r_z(x)
\right\},
\]
where \(0\log(0/r_z(x))=0\).
The unique minimizer of \(D(q\Vert r_z)\) over
\(q\in\mathcal F_z(o)\) is
\[
q^\star(x)
=
o(x_{\operatorname{obs}(z)},z)
\frac{r_z(x)}
{\displaystyle
\sum_{x':\,x'_{\operatorname{obs}(z)}
=x_{\operatorname{obs}(z)}}r_z(x')}.
\]
The solution \(q^\star\) reproduces the observed-data
probabilities under pattern \(z\).
For the selected full-data distribution \(p\) with
\(p(\cdot,z)=q^\star\), we have
\[
p(x_{\operatorname{mis}(z)}\mid
  x_{\operatorname{obs}(z)},Z=z)
=
\frac{q^\star(x)}{o(x_{\operatorname{obs}(z)},z)}
=
\frac{r_z(x)}
{\sum_{x'_{\operatorname{mis}(z)}}r_z(x')},
\]
whenever \(o(x_{\operatorname{obs}(z)},z)>0\),
where the observed coordinates are held fixed in the sum.
The reference array \(r_z\) thus determines the
conditional distribution of the missing values.
Appendix C.3 proves the minimization result, and
Appendices C.4 and C.6 specify the reference arrays
for the constructions of \citet{sadinle2017itemwise}
and \citet{chen2022pattern}, respectively.

\section{Confidence sets for compatible full-data distributions}
\label{sec:preimage-confidence}
\subsection{Bootstrap construction and coverage}
\label{sec:refitted-bootstrap}
To account for both non-identification and sampling uncertainty,
we construct a confidence set for \(T^{-1}(o_\star)\cap\mathcal M\)
by including all \(p\in\mathcal M\) whose observed-data
distribution \(T(p)\) lies in a confidence region for the
true observed-data law \(o_\star\).
Related approaches to inference on partially identified sets
include the Bayesian method of \citet{kline2016}
and the optimization-based confidence intervals of
\citet{horowitz2023}.

To obtain this observed-data confidence region, we draw
bootstrap samples from the constrained MLE
\(\widetilde o_n\) defined in
Section~\ref{sec:constrained-lrt} and compute the
constrained MLE over \(\overline{T(\mathcal M)}\)
for each sample.
To account for possible boundaries and singularities of
\(\overline{T(\mathcal M)}\), we use a deterministic
bootstrap sample size \(m=m_n\), with \(m_n\to\infty\)
and \(m_n/n\to0\), following
\citet[Remark~2.9]{drton2009likelihood} and
\citet[Theorem~3]{bickel1997resampling}.
Under the following assumptions, the smaller sample size
makes the estimation error in \(\widetilde o_n\)
asymptotically negligible relative to the bootstrap
sampling variation.

\begin{assumption}
\label{ass:model}
The spaces \(\mathcal X\) and \(\mathcal Z\) are finite and
do not depend on \(n\).
The restriction \(\mathcal M\) is specified independently
of the data and contains the true full-data law \(p_\star\).
The observations \(Y_1,\ldots,Y_n\) are i.i.d. with
distribution \(o_\star=T(p_\star)\).
\end{assumption}

\begin{assumption}
\label{ass:cone-fit}
The law \(o_\star\) belongs to \(\mathcal O_+\), and
\(\overline{T(\mathcal M)}\) is Chernoff-regular at \(o_\star\).
\end{assumption}

Under these assumptions, let
\(\Pi:\mathcal O\to\overline{T(\mathcal M)}\)
select, for each \(o\in\mathcal O\), a minimizer of
\(D_{\mathrm{KL}}(o\Vert q)\) over
\(q\in\overline{T(\mathcal M)}\), using a fixed
measurable rule if the minimizer is not unique.
Set \(\widetilde o_n=\Pi(\widehat o_n)\).
Conditional on the original data \(Y_1,\ldots,Y_n\),
draw \(Y_1^*,\ldots,Y_m^*\) independently from
\(\widetilde o_n\). Let \(\widehat o_m^*\) denote
their empirical distribution and
\(\widetilde o_m^*=\Pi(\widehat o_m^*)\) the corresponding
constrained MLE.
Write \(P^*\) and \(E^*\) for probability and expectation
conditional on \(Y_1,\ldots,Y_n\).
For \(v\in\mathbb R^K\), write
\(\|v\|_\infty=\max_{1\leq j\leq K}|v_j|\).
The following theorem establishes the asymptotic
coverage of the resulting confidence sets.

\begin{theorem}
\label{thm:refitted-coverage}
Under Assumptions~\ref{ass:model} and~\ref{ass:cone-fit}, suppose
\(m\to\infty\) and \(m/n\to0\). Fix \(0<\alpha<1\) and assume that the \((1-\alpha)\)-quantile of the limiting distribution of
\(\sqrt n\|\widetilde o_n-o_\star\|_\infty\) is positive.
Define the conditional bootstrap \((1-\alpha)\)-quantile by
\[
\widetilde c_{n,m,\alpha}^*
=\inf\{t\geq0:P^*(\sqrt m\|\widetilde o_m^*-\widetilde o_n\|_\infty\leq t)\geq1-\alpha\}.
\]
Then the observed-law region and the full-data confidence set
\begin{align*}
\widetilde C_n
&=\{o\in\mathcal O:
\sqrt n\|\widetilde o_n-o\|_\infty\leq\widetilde c_{n,m,\alpha}^*\},\\
\mathcal P_{n,\mathcal M}
&=T^{-1}(\widetilde C_n)\cap\mathcal M
 \end{align*}
satisfy
\[
o_\star^{\otimes n}
\{T^{-1}(o_\star)\cap\mathcal M
\subseteq\mathcal P_{n,\mathcal M}\}
=o_\star^{\otimes n}\{o_\star\in\widetilde C_n\}
\longrightarrow1-\alpha.
\]
\end{theorem}

The proof is given in Appendix D.1, which also shows
that the limiting quantile is positive for every
\(0<\alpha<1\) if the tangent cone at \(o_\star\)
contains a linear subspace of positive dimension.
The coverage guarantee holds at each fixed \(o_\star\)
satisfying the theorem's conditions, including boundary
and singular points of \(\overline{T(\mathcal M)}\),
but is not uniform.

In practice, we replace \(\widetilde c^*_{n,m,\alpha}\)
by the empirical \((1-\alpha)\)-quantile of \(B_n\)
conditionally independent replicates of
\(\sqrt m\|\widetilde o_m^*-\widetilde o_n\|_\infty\).
If \(B_n\to\infty\), the resulting confidence sets
retain asymptotic coverage \(1-\alpha\) under the joint
law of the original and bootstrap samples
(Appendix D.1).

\subsection{Confidence sets for functionals and identifying selections}

We use Theorem~\ref{thm:refitted-coverage} to construct simultaneous confidence
intervals for the ranges of a finite collection of
full-data functionals \(\theta_1,\ldots,\theta_r\),
such as means, variances and conditional probabilities.
For a nonempty set \(A\subseteq\mathcal M\) and a
functional \(\theta:\mathcal M\to\mathbb R\) attaining
its minimum and maximum on \(A\), define
\[
I_\theta(A)
=
\left[
\min_{p\in A}\theta(p),
\max_{p\in A}\theta(p)
\right],
\qquad
I_\theta(\varnothing)=\varnothing.
\]
The following corollary shows that
\(I_{\theta_\ell}(\mathcal P_{n,\mathcal M})\)
simultaneously contains
\(I_{\theta_\ell}\{T^{-1}(o_\star)\cap\mathcal M\}\)
for every \(\ell=1,\ldots,r\), with asymptotic
probability at least \(1-\alpha\).

\begin{corollary}
\label{cor:ranges}
Under the conditions of Theorem~\ref{thm:refitted-coverage},
suppose additionally that \(\mathcal M\) is compact and
\(\theta_1,\ldots,\theta_r:\mathcal M\to\mathbb R\)
are a fixed finite collection of continuous functionals.
Then
\[
\liminf_{n\to\infty}o_\star^{\otimes n}
\left\{
I_{\theta_\ell}(T^{-1}(o_\star)\cap\mathcal M)
\subseteq I_{\theta_\ell}(\mathcal P_{n,\mathcal M})
\text{ for all }\ell=1,\ldots,r
\right\}
\geq1-\alpha.
\]
\end{corollary}

The proof is given in Appendix D.3.
Since conditional probabilities may not be defined
throughout \(\mathcal M\), Appendix D.3 also establishes
simultaneous coverage for bounded functionals defined
on a subset of \(\mathcal M\) containing
\(T^{-1}(o_\star)\cap\mathcal M\), without requiring
continuity or attainment of extrema.

The same observed-data confidence region can also
be used to construct simultaneous confidence sets
for the full-data distributions selected under
different identifying assumptions.

\begin{proposition}[Simultaneous confidence sets for identifying selections]
\label{prop:nps-selected-coverage}
Suppose that the conditions of Theorem~\ref{thm:refitted-coverage}
hold and that \(o_\star\in\mathcal O_0\subseteq\mathcal O_+\).
Let \(s_1,\ldots,s_J:\mathcal O_0\to\mathcal R\) be a fixed,
nonempty finite family of selections satisfying
\(T\{s_j(o)\}=o\) for every \(o\in\mathcal O_0\) and
\(j=1,\ldots,J\). With the \emph{same} observed-law confidence
region \(\widetilde C_n\) for every selection, define
\[
\mathcal S_{n,j}
=\{s_j(o):o\in\widetilde C_n\cap\mathcal O_0\},
\qquad j=1,\ldots,J.
\]
Then
\[
o_\star^{\otimes n}
\bigl\{s_j(o_\star)\in\mathcal S_{n,j}
\text{ for every }j=1,\ldots,J\bigr\}
\longrightarrow 1-\alpha.
\]
\end{proposition}

Since \(T\{s_j(o)\}=o\), the event
\(s_j(o_\star)\in S_{n,j}\) is equivalent to
\(o_\star\in\widetilde C_n\) for every \(j\).
The confidence sets simultaneously cover the
selected full-data distributions, which need not
coincide with the true full-data distribution \(p_\star\).
The proof is given in Appendix D.2.

\section{Parental education and mathematics performance in PISA}
\label{sec:pisa-application}
\subsection{Data}
\label{sec:pisa-data}

We use data for 4,979 German students from the 2009
Programme for International Student Assessment (PISA),
previously analysed by \citet{chen2022pattern}.
For this illustration, we treat the records as independent
and identically distributed without accounting for
the survey design.

Following \citet{chen2022pattern}, we define three
categorical variables. Mathematics performance
\(X_1\in\{0,1,2\}\) is obtained by averaging each
student's five mathematics plausible values and
classifying the average into three categories:
below PISA proficiency level 2, levels 2 and 3,
and level 4 or above, respectively
\citep[Table~I.3.1]{oecd2010pisa}.
Let \(X_2,X_3\in\{0,1\}\) indicate whether the
father and mother, respectively, have a college
degree or higher. Thus
\(\mathcal X=\{0,1,2\}\times\{0,1\}^2\).

Mathematics performance is always observed,
\(Z_1=1\) and \(\mathcal Z=\{1\}\times\{0,1\}^2\).
The four missingness patterns
\((Z_2,Z_3)=11,10,01,00\) occur in 3,282, 230,
341 and 1,126 records, respectively.
Hence the observed-data space has
\(K=|\mathcal Y|=12+6+6+3=27\) elements,
all of which occur in the sample.
We denote the empirical observed-data distribution
by \(\widehat o_n\), with \(n=4979\).

\subsection{Testing missingness assumptions}
\label{sec:pisa-testing}

We use the likelihood-ratio test of
Section~\ref{sec:constrained-lrt} to examine three
nested restrictions on the full-data distribution:
missing completely at random (MCAR), outcome
independence (OI), and a common score-shift extension
of OI. Each restriction \(\mathcal M\) determines an
observable null \(\overline{T(\mathcal M)}\), which
can be tested using the observed data.

\medskip
\noindent\textit{Outcome independence.}
The class \(\mathcal M_{\mathrm{OI}}\), defined in
\eqref{eq:oi-class}, requires
$
X_1\perp(Z_2,Z_3)\mid(X_2,X_3).
$
Under OI, the probability of reporting parental education
may depend on the actual education values, but not
additionally on mathematics performance once parental
education is fixed. Unlike MCAR, OI therefore allows
missingness to depend on unobserved education values.

\medskip
\noindent\textit{A common score shift.}
We extend OI by allowing the distribution of mathematics
performance, conditional on parental education, to vary
with the number of missing parental-education variables.
For an education pair \(u=(x_2,x_3)\), let
\(o^{\mathrm{com}}_{X_1\mid X_{-1}}(x_1\mid u)\)
denote the mathematics-score distribution among students
with parental education \(u\) who report both parents'
education. Let \(m(z)=2-z_2-z_3\) be the number of missing
parental-education variables, and let \(\delta\in\mathbb R\)
control how the score distribution changes with each
additional missing variable. The same \(\delta\) is used
for all education pairs and missingness patterns.
The model requires
\begin{equation}
p(X_1=x_1\mid X_{-1}=u,Z=z)
=
\frac{
o^{\mathrm{com}}_{X_1\mid X_{-1}}(x_1\mid u)
\exp\{-\delta m(z)x_1\}
}{
\displaystyle
\sum_{a=0}^2
o^{\mathrm{com}}_{X_1\mid X_{-1}}(a\mid u)
\exp\{-\delta m(z)a\}
}.
\label{eq:pisa-score-shift}
\end{equation}
Let \(\mathcal M_{\mathrm{shift}}\) denote the class
of full-data distributions \(p\) satisfying \eqref{eq:pisa-score-shift}
for some \(\delta\in\mathbb R\), with \(o=T(p)\),
whenever \(p(X_{-1}=u,Z=z)>0\).
If \(p(X_{-1}=u,Z=\mathbf 1)=0\),
\(o^{\mathrm{com}}_{X_1\mid X_{-1}}(\cdot\mid u)\)
in \eqref{eq:pisa-score-shift} is replaced by an unspecified probability
vector on \(\mathcal X_1\), shared across patterns
for that \(u\), as specified in Appendix E.1.
A positive \(\delta\) shifts probability towards lower
mathematics scores as more parental-education variables
are missing. Setting \(\delta=0\) recovers OI, so
\(\mathcal M_{\mathrm{MCAR}}\subseteq
\mathcal M_{\mathrm{OI}}\subseteq
\mathcal M_{\mathrm{shift}}\).

The computed likelihood-ratio statistics for MCAR,
OI and the common-shift model are \(447.742\),
\(88.049\) and \(3.777\), respectively.
By Corollary~\ref{cor:observable-chi-square-bound}
and the calculations in Appendices B.5 and E.2,
the corresponding conservative reference distributions
are \(\chi^2_{12}\), \(\chi^2_{10}\) and \(\chi^2_9\).
At the 5\% level, MCAR and OI are rejected. The departure from OI is visible in the highest
mathematics category. Among students who reported neither parent's
education, the proportion in this category was lower than in any of
the four parental-education groups with complete records. Under OI,
the corresponding population probability must lie within the range
of the four group probabilities.

The common-shift model is not rejected (reference \(p\)-value \(0.93\)).
The fitted shift, \(\widehat\delta=0.48\), indicates that, at the same
parental education levels, students with higher mathematics scores
were more likely to report both parents' education. Appendix~E.3
verifies all three test decisions.

\subsection{Selecting a full-data distribution}
\label{sec:pisa-selection}

We compare two pattern graphs from \citet{chen2022pattern}, \(G_1\)
and \(G_2\), with the Sadinle--Reiter (SR) no-self-censoring method
and minimum pattern drift (MPD). Both graphs use complete records to
estimate the unreported education level when only one parent's
education is reported. They differ when neither parent's education
is reported. Within each mathematics performance category, \(G_1\)
uses the joint distribution of parental education estimated for
students who reported only their mother's education. \(G_2\) also
includes students who reported both parents' education in this
reference group.

All four methods select full-data distributions from
\(T^{-1}(\widehat o_n)\), so they reproduce the same
observed-data distribution and have identical
observed-data likelihoods. However, their selected
full-data distributions differ. For example, the
estimated probabilities
\(P(X_1=2\mid X_2=0,X_3=1)\) are
38.2\%, 39.2\%, 42.1\% and 34.8\% under
\(G_1\), \(G_2\), SR and MPD, respectively.
These differences reflect the identifying assumptions
rather than differences in observed-data fit.

\subsection{Bootstrap ranges for full-data probabilities}
\label{sec:pisa-bootstrap-ranges}

The preceding identification analysis holds the empirical
observed-data distribution \(\widehat o_n\) fixed.
We now account for sampling uncertainty when estimating
the ranges of full-data probabilities under different
missingness restrictions. Specifically, we consider
\(P(X_1=2\mid X_2=x_2,X_3=x_3)\) under the unrestricted,
MCAR, OI and common-shift models. For each restriction
\(\mathcal M\), we construct the full-data confidence set
\(\mathcal P_{n,\mathcal M}\) using the refitted bootstrap
of Section~\ref{sec:refitted-bootstrap}, with
\(m=\lfloor n^{0.8}\rfloor=907\) observations in each
bootstrap sample and 5,000 bootstrap repetitions.
Each bootstrap sample is generated from the fitted
observed-data distribution and refitted under the
corresponding model. The confidence radius is the
empirical 0.95-quantile of
\(\sqrt m\|\widetilde o_m^*-\widetilde o_n\|_\infty\)
divided by \(\sqrt n\).

For each parental-education pair \(u=(x_2,x_3)\),
we calculate numerical approximations to the infimum
and supremum of \(P(X_1=2\mid X_{-1}=u)\) over
the subset of \(\mathcal P_{n,\mathcal M}\) satisfying
\(p(X_{-1}=u)>0\).
For every \(p\in T^{-1}(o_\star)\cap\mathcal M\)
with \(o_\star\in\mathcal O_+\),
\(
p(X_{-1}=u)
\geq \sum_{a=0}^2 o_\star(a,u,\mathbf1)>0.
\)
Thus the domain-restricted coverage result in
Appendix D.3 applies under the conditions of Theorem 4.
Table~\ref{tab:pisa-bootstrap-ranges} reports the
resulting numerical intervals.

\begin{table}[tbp]
\centering
\caption{Numerical approximations to 95\% bootstrap ranges for
\(P(X_1=2\mid X_2=x_2,X_3=x_3)\) under four
full-data restrictions. Columns give the father's
and mother's education indicators, respectively,
with one denoting a college degree or higher.}
\label{tab:pisa-bootstrap-ranges}
{\small
\setlength{\tabcolsep}{5pt}
\begin{tabular}{lcccc}
\hline
Restriction & \((0,0)\) & \((0,1)\) & \((1,0)\) & \((1,1)\)\\
\hline
Unrestricted
& [0.108, 0.606] & [0.044, 0.915]
& [0.117, 0.821] & [0.245, 0.732]\\
\(\mathcal M_{\mathrm{shift}}\)
& [0.157, 0.413] & [0.095, 0.755]
& [0.194, 0.656] & [0.332, 0.624]\\
\(\mathcal M_{\mathrm{OI}}\)
& [0.194, 0.341] & [0.176, 0.725]
& [0.347, 0.617] & [0.495, 0.623]\\
\(\mathcal M_{\mathrm{MCAR}}\)
& [0.204, 0.332] & [0.182, 0.692]
& [0.319, 0.543] & [0.419, 0.523]\\
\hline
\end{tabular}
}
\end{table}

The coverage guarantee of Theorem~\ref{thm:refitted-coverage}
requires correct model specification and global
constrained likelihood fits. Global optimality of
the numerical OI and common-shift likelihood fits
and endpoint optimizations has not been established.
The reported intervals should therefore be interpreted
as numerical approximations rather than certified
outer intervals.

\section{Discussion}

The two-space formulation makes explicit the mathematical
structures underlying missing-data problems, thereby
providing a basis for applying established mathematical
and statistical tools.
We use tangent cones of observable model images to study
likelihood-ratio tests and the convexity of observation
preimages to construct nonparametrically saturated models.
The relationship between the two spaces further allows
us to translate bootstrap confidence regions for the
observed-data distribution into confidence sets for
all compatible full-data distributions.

Several directions warrant further investigation:
extending the theory to continuous variables,
developing statistically and computationally tractable
methods when the dimensions of the distribution spaces
grow with sample size, and establishing valid inference
after data-dependent selection of missingness models.
The last problem is particularly relevant because our
confidence set coverage guarantee assumes a prespecified
model.

\section*{Declaration of the use of generative AI and AI-assisted technologies}
During preparation of this manuscript, OpenAI ChatGPT, including its Astra configuration, 
was used to assist with drafting, mathematical review, LaTeX editing, and computational-code development. The authors reviewed and edited the resulting material and take responsibility for the scientific content.

\section*{Acknowledgement}

Jonas Wallin and Zhen Xiong were supported by the Swedish Research Council (grant no. 2023-04170).

\bibliographystyle{plainnat}
\bibliography{paper-ref}
\clearpage
\appendix
\counterwithin{equation}{section}
\counterwithin{lemma}{section}
\counterwithin{table}{section}
\counterwithin{figure}{section}


We retain the finite spaces and observation map of Section 2 of the
main article. Thus \(X\in\mathcal X=\prod_{j=1}^d\mathcal X_j\),
\(Z\in\mathcal Z\subseteq\{0,1\}^d\), and
\(\operatorname{obs}(z)=\{j:z_j=1\}\), with complementary index set
\(\operatorname{mis}(z)\). The observed record
\(Y=(X_{\operatorname{obs}(Z)},Z)\) takes values in \(\mathcal Y\).
The probability simplices \(\mathcal R\) and \(\mathcal O\) contain
the full-data and observed-data laws, respectively. For a pattern
\(z\) and an observed value \(a\in\mathcal X_{\operatorname{obs}(z)}\),
\[
T(p)(a,z)=\sum_{x:x_{\operatorname{obs}(z)}=a}p(x,z).
\]
We write \(\mathcal O_+\) for the strictly positive observed laws,
\(o_Z(z)=\sum_a o(a,z)\) for the pattern probabilities, and
\(\mathbf1\) for the vector of ones of the required dimension; as a
missingness pattern it denotes complete cases. For an observed law
\(o\), \(o^{\otimes n}\) is the law of \(n\) independent records
with common law \(o\). For probability mass functions \(q,r\) on any
common finite space, including a sample space \(\mathcal Y^n\),
\(\rho_{\mathrm{TV}}(q,r)=\frac12\sum_y|q(y)-r(y)|\).
Result numbers in subsection headings refer to the main article;
lemmas stated below are numbered within this appendix.

\section{Observable implications and testability}
\phantomsection
\label{app:observable-testability}

\subsection{Proof of Proposition 1}

\begin{proof}
The first equality follows from the definition of
\(T(\mathcal M)\).
Since \(\mathcal Y\) is finite,
\[
E_{o^{\otimes n}}[\phi]
=
\sum_{(y_1,\ldots,y_n)\in\mathcal Y^n}
\phi(y_1,\ldots,y_n)\prod_{i=1}^n o(y_i).
\]
The rejection probability \(E_{o^{\otimes n}}[\phi]\)
is a polynomial in the observed-data probabilities
\(o(y)\) and hence is continuous in \(o\).
Therefore,
\[
\sup_{o\in T(\mathcal M)}
E_{o^{\otimes n}}[\phi]
=
\sup_{o\in\overline{T(\mathcal M)}}
E_{o^{\otimes n}}[\phi],
\]
which proves the second equality.
Finally,
\(T(\operatorname{sat}_T(\mathcal M))=T(\mathcal M)\),
so the last equality follows.
\end{proof}

\subsection{Proof of Theorem 1}

\begin{proof}
Suppose first that \(o_0\in\overline{T(\mathcal M)}\).
By Proposition 1 of the main article, every test
\(\phi_n\) satisfying
\[
\sup_{o\in T(\mathcal M)}
E_{o^{\otimes n}}[\phi_n]\leq\alpha
\]
also satisfies
\(E_{o_0^{\otimes n}}[\phi_n]\leq\alpha\).
Hence its power at \(o_0\) cannot converge to one.

Conversely, suppose that
\(o_0\notin\overline{T(\mathcal M)}\).
Since \(\overline{T(\mathcal M)}\) is closed,
\[
\delta=
\inf_{o\in\overline{T(\mathcal M)}}
\rho_{\mathrm{TV}}(o_0,o)>0.
\]
Let \(\widehat o_n\) be the empirical distribution
of \(Y_1,\ldots,Y_n\), and define
\[
D_n=
\inf_{o\in\overline{T(\mathcal M)}}
\rho_{\mathrm{TV}}(\widehat o_n,o),
\qquad
\psi_n=\ind\{D_n>\delta/2\}.
\]
For every \(o\in\overline{T(\mathcal M)}\),
\[
D_n
\leq\rho_{\mathrm{TV}}(\widehat o_n,o)
=\frac12\sum_{y\in\mathcal Y}
|\widehat o_n(y)-o(y)|.
\]
Thus \(\psi_n=1\) implies
\(|\widehat o_n(y)-o(y)|>\delta/K\)
for some \(y\in\mathcal Y\), where \(K=|\mathcal Y|\).
By Hoeffding's inequality and a union bound,
\[
\sup_{o\in\overline{T(\mathcal M)}}
E_{o^{\otimes n}}[\psi_n]
\leq 2K\exp(-2n\delta^2/K^2).
\]

Under \(o_0\), the triangle inequality gives
\[
D_n\geq
\delta-\rho_{\mathrm{TV}}(\widehat o_n,o_0).
\]
Since \(\rho_{\mathrm{TV}}(\widehat o_n,o_0)\to0\)
in probability, \(E_{o_0^{\otimes n}}[\psi_n]\to1\).

Define
\[
N=
\left\lceil
\frac{K^2}{2\delta^2}\log\frac{2K}{\alpha}
\right\rceil,
\qquad
\phi_n=
\begin{cases}
0, & n<N,\\
\psi_n, & n\geq N.
\end{cases}
\]
For \(n\geq N\),
\(2K\exp(-2n\delta^2/K^2)\leq\alpha\).
Consequently,
\[
\sup_{o\in T(\mathcal M)}
E_{o^{\otimes n}}[\phi_n]\leq\alpha
\qquad\text{for every }n\geq1.
\]
Since \(N\) is finite and
\(E_{o_0^{\otimes n}}[\psi_n]\to1\),
we have \(E_{o_0^{\otimes n}}[\phi_n]\to1\).
\end{proof}
\subsection{Proof of Proposition 2}

\begin{proof}
Section 3.1 of the main article establishes that
\(T(\mathcal M_{\mathrm{MCAR}})=\mathcal C_{\mathrm{comp}}\).
Since \(\mathcal X\) and \(\mathcal Z\) are finite,
\(\mathcal R\) is compact. The continuous map
\(p\mapsto p_Xp_Z\) maps \(\mathcal R\) onto
\(\mathcal M_{\mathrm{MCAR}}\), so
\(\mathcal M_{\mathrm{MCAR}}\) is compact.
By continuity of \(T\), \(\mathcal C_{\mathrm{comp}}\)
is compact and hence closed. Therefore,
\(
\overline{T(\mathcal M_{\mathrm{MCAR}})}
=\mathcal C_{\mathrm{comp}}.
\)
By Definition 2 of the main article, MCAR is testable
if and only if
\(\mathcal C_{\mathrm{comp}}\subset\mathcal O\).
Suppose first that there exist distinct \(z,z'\in\mathcal Z\) and
\(j\in\operatorname{obs}(z)\cap\operatorname{obs}(z')\).
Choose distinct \(a,b\in\mathcal X_j\).
There exists an observed data distribution \(o\in\mathcal O\) with
\(o_Z(z)>0\), \(o_Z(z')>0\),
\(o(X_j=a\mid Z=z)=1\), and
\(o(X_j=b\mid Z=z')=1\).
Such an \(o\) cannot belong to
\(\mathcal C_{\mathrm{comp}}\), since no distribution on
\(\mathcal X\) can have these two incompatible marginals on \(X_j\).
Therefore
\(\mathcal C_{\mathrm{comp}}\subset\mathcal O\), and
\(\mathcal M_{\mathrm{MCAR}}\) is testable.

Conversely, suppose
\(\operatorname{obs}(z)\cap\operatorname{obs}(z')=\varnothing\)
for every pair of distinct \(z,z'\in\mathcal Z\).
Fix \(o\in\mathcal O\). For each \(z\) with \(o_Z(z)>0\), let
\(o_z=o(X_{\operatorname{obs}(z)}\mid Z=z)\).
The coordinate sets corresponding to these distributions are pairwise
disjoint. Hence the collection
\(\{o_z:o_Z(z)>0\}\) admits a common distribution \(p_X\) on
\(\mathcal X\), for example by taking their product and assigning
arbitrary distributions to coordinates not observed under any
positive-probability pattern.

Let \(p_Z=o_Z\) and define \(p(x,z)=p_X(x)p_Z(z)\).
Then \(p\in\mathcal M_{\mathrm{MCAR}}\). For every \(z\) with
\(o_Z(z)>0\), the marginal of \(p_X\) on
\(\mathcal X_{\operatorname{obs}(z)}\) is \(o_z\), so
\[
T(p)(x_{\operatorname{obs}(z)},z)
=o_Z(z)o(x_{\operatorname{obs}(z)}\mid Z=z)
=o(x_{\operatorname{obs}(z)},z).
\]
If \(o_Z(z)=0\), both sides are zero. Thus \(T(p)=o\).
Since \(o\in\mathcal O\) was arbitrary,
\(T(\mathcal M_{\mathrm{MCAR}})=\mathcal O\), and
\(\mathcal M_{\mathrm{MCAR}}\) is not testable.
\end{proof}

\subsection{Non-testability of missing always at random}

\begin{proof}
Fix \(o\in\mathcal O\). We construct
\(p\in\mathcal M_{\mathrm{MAAR}}\) such that \(T(p)=o\).

For a distribution \(\mu\) on \(\mathcal X\), write
\[
\mu_z(a)=\sum_{x:x_{\operatorname{obs}(z)}=a}\mu(x).
\]
Under MAAR, a full-data distribution \(p\) with marginal
distribution \(\mu\) for \(X\) satisfies
\[
T(p)(a,z)=\mu_z(a)\lambda_z(a).
\]
To reproduce \(o\), we need
\(\lambda_z(a)=o(a,z)/\mu_z(a)\) whenever \(o(a,z)>0\).
Setting \(\lambda_z(a)=0\) whenever \(o(a,z)=0\),
we seek a marginal distribution \(\mu\) such that
\[
\sum_{z\in\mathcal Z}
\lambda_z(x_{\operatorname{obs}(z)})=1
\qquad\text{for every }x\in\mathcal X
\text{ with }\mu(x)>0.
\]

Let \(S_o=\{(a,z)\in\mathcal Y:o(a,z)>0\}\) and maximize
\[
\Phi(\mu)
=\sum_{(a,z)\in S_o}o(a,z)\log\mu_z(a)
\]
over all probability distributions on \(\mathcal X\),
with \(\Phi(\mu)=-\infty\) if \(\mu_z(a)=0\) for some
\((a,z)\in S_o\).
Since \(\Phi\) is upper semicontinuous on the compact
probability simplex and finite at the uniform distribution,
it attains its maximum at some \(\mu^\star\), with
\(\mu_z^\star(a)>0\) for every \((a,z)\in S_o\).

Define
\[
\lambda_z(a)=
\begin{cases}
o(a,z)/\mu_z^\star(a), & (a,z)\in S_o,\\
0, & (a,z)\notin S_o,
\end{cases}
\qquad
D(x)=\sum_{z\in\mathcal Z}
\lambda_z(x_{\operatorname{obs}(z)}).
\]
For each \(x\in\mathcal X\), let
\(\mu_\varepsilon=(1-\varepsilon)\mu^\star
+\varepsilon\delta_x\), where \(0\leq\varepsilon<1\)
and \(\delta_x\) is the unit point mass at \(x\).
By optimality of \(\mu^\star\),
\[
\begin{aligned}
0
&\geq
\left.\frac{d}{d\varepsilon}
\Phi(\mu_\varepsilon)\right|_{\varepsilon=0+}\\
&=
\sum_{(a,z)\in S_o}
o(a,z)
\frac{\ind\{x_{\operatorname{obs}(z)}=a\}
-\mu_z^\star(a)}{\mu_z^\star(a)}
=D(x)-1.
\end{aligned}
\]
Hence \(D(x)\leq1\) for every \(x\in\mathcal X\).
Since its summands are nonnegative,
\(\lambda_z(a)\in[0,1]\) for every \((a,z)\in\mathcal Y\).
Moreover,
\[
\sum_{x\in\mathcal X}\mu^\star(x)D(x)
=
\sum_{(a,z)\in\mathcal Y}
\mu_z^\star(a)\lambda_z(a)
=
\sum_{(a,z)\in\mathcal Y}o(a,z)=1.
\]
It follows that \(D(x)=1\) whenever \(\mu^\star(x)>0\).

Define
\[
p(x,z)=\mu^\star(x)\lambda_z(x_{\operatorname{obs}(z)}).
\]
For every \(x\in\mathcal X\),
\[
\sum_{z\in\mathcal Z}p(x,z)
=\mu^\star(x)D(x)=\mu^\star(x).
\]
Thus \(p\) is a probability distribution with marginal
distribution \(\mu^\star\) for \(X\), and
\[
p(Z=z\mid X=x)=\lambda_z(x_{\operatorname{obs}(z)})
\]
whenever \(\mu^\star(x)>0\).
Hence \(p\in\mathcal M_{\mathrm{MAAR}}\) by the
definition in Section~3.3 of the main article.

Finally, for every \((a,z)\in\mathcal Y\),
\[
T(p)(a,z)
=\lambda_z(a)\mu_z^\star(a)
=o(a,z).
\]
Since \(o\) was arbitrary,
\(T(\mathcal M_{\mathrm{MAAR}})=\mathcal O\).
\end{proof}

\section{Likelihood-ratio theory}
\phantomsection
\label{app:likelihood-theory}

\subsection{Multinomial bounds and local geometry}
\label{app:multinomial-lemmas}

We collect three lemmas used in
Appendices~\ref{app:likelihood-theory}
and~\ref{app:bootstrap-proofs}.
Enumerate \(\mathcal Y=\{y_1,\ldots,y_K\}\), with \(K\geq2\),
and write \(o_j=o(y_j)\) and
\(\widehat o_{n,j}=n^{-1}\sum_{i=1}^n\ind\{Y_i=y_j\}\).
For \(q,r\in\mathcal O\), let
\(D_{\mathrm{KL}}(q\Vert r)=\sum_j q_j\log(q_j/r_j)\),
using natural logarithms. Terms with \(q_j=0\) are zero,
and the divergence is \(+\infty\) if \(q_j>0=r_j\) for some \(j\).
Let \(\mathcal H=\{u\in\mathbb R^K:\sum_j u_j=0\}\).
Write \(\|\cdot\|_1\) and \(\|\cdot\|_2\) for the usual
\(\ell^1\) and Euclidean norms, respectively.
For \(r\in\mathcal O_+\), define the Fisher inner product
\(\langle u,v\rangle_r=\sum_j u_jv_j/r_j\)
and the induced norm \(\|u\|_r^2=\langle u,u\rangle_r\).

We first record several bounds used in the subsequent proofs.
For \(q\in\mathcal O\) and \(r\in\mathcal O_+\),
the inequality \(\log x\le x-1\) gives
\begin{equation}
D_{\mathrm{KL}}(q\Vert r)
\le\sum_{j=1}^K q_j\left(\frac{q_j}{r_j}-1\right)
=\sum_{j=1}^K\frac{(q_j-r_j)^2}{r_j}
=\|q-r\|_r^2.
\label{eq:kl-quadratic-bound}
\end{equation}
For every integer \(k\geq1\), Pinsker's inequality
\citep[Lemma~2.5(i)]{tsybakov2009introduction}
and the additivity of KL divergence give
\begin{equation}
\rho_{\mathrm{TV}}(q^{\otimes k},r^{\otimes k})
\le\{kD_{\mathrm{KL}}(q\Vert r)/2\}^{1/2}
\le\{k\|q-r\|_r^2/2\}^{1/2}.
\label{eq:multinomial-product-tv}
\end{equation}

For any \(r\in\mathcal O\), summing
\(\operatorname{Var}(\widehat o_{n,j})=r_j(1-r_j)/n\)
over \(j\) and using
\(\|v\|_1^2\le K\|v\|_2^2\) and \(\|r\|_2^2\ge1/K\)
gives
\begin{equation}
E_{r^{\otimes n}}\|\widehat o_n-r\|_2^2
=\frac{1-\|r\|_2^2}{n},
\qquad
E_{r^{\otimes n}}\rho_{\mathrm{TV}}(\widehat o_n,r)^2
\le\frac{K-1}{4n}.
\label{eq:face-tv-second-moment}
\end{equation}

The following lemma establishes consistency and the
convergence rate of the constrained maximum likelihood
estimator, even when the minimizer is not unique.

\begin{lemma}
\label{lem:kl-projection}
Let \(\mathcal C\subseteq\mathcal O\) be closed and
\(r\in\mathcal C\cap\mathcal O_+\).
For every \(q\in\mathcal O\), a minimizer \(\Pi(q)\) of
\(D_{\mathrm{KL}}(q\Vert\cdot)\) over \(\mathcal C\)
exists, and every minimizer satisfies
\begin{equation}
\|\Pi(q)-r\|_1
\le\|q-r\|_1+\sqrt2\|q-r\|_r.
\label{eq:kl-projection-bound}
\end{equation}
Under independent sampling from \(r\),
every choice of \(\Pi(\widehat o_n)\) converges almost
surely to \(r\). For any measurable choice,
\(\|\Pi(\widehat o_n)-r\|_1
=O_{r^{\otimes n}}(n^{-1/2})\)
uniformly over \(r\in\mathcal C\cap\mathcal O_+\).
\end{lemma}

\begin{proof}
Since \(\mathcal C\) is compact and
\(D_{\mathrm{KL}}(q\Vert\cdot)\) is lower semicontinuous
and finite at \(r\), a minimizer exists.
By Pinsker's inequality, optimality of \(\Pi(q)\)
and \eqref{eq:kl-quadratic-bound},
\[
\|\Pi(q)-q\|_1^2
\le2D_{\mathrm{KL}}\{q\Vert\Pi(q)\}
\le2D_{\mathrm{KL}}(q\Vert r)
\le2\|q-r\|_r^2.
\]
The triangle inequality gives
\eqref{eq:kl-projection-bound}.

Since \(\sum_j r_j=1\), Cauchy--Schwarz gives
\(\|v\|_1\le\|v\|_r\).
Hence \eqref{eq:kl-projection-bound} implies
\[
\|\Pi(\widehat o_n)-r\|_1
\le(1+\sqrt2)\|\widehat o_n-r\|_r.
\]
For each fixed \(r\), the right-hand side converges
almost surely to zero by the strong law.
Moreover,
\[
E_{r^{\otimes n}}\|\widehat o_n-r\|_r^2
=\sum_{j=1}^K\frac{1-r_j}{n}
=\frac{K-1}{n}.
\]
Therefore,
\[
\sup_{r\in\mathcal C\cap\mathcal O_+}
E_{r^{\otimes n}}\|\Pi(\widehat o_n)-r\|_1^2
\le\frac{(1+\sqrt2)^2(K-1)}{n}.
\]
Markov's inequality gives the stated uniform rate.
\end{proof}

To establish uniform control of the Type~I error in
Appendix~\ref{proof:uniform-lrt-face}, we allow the
true observed-data distribution to vary with \(n\).
The following lemma gives the corresponding central
limit theorem and a uniform quadratic expansion
of the KL divergence.

\begin{lemma}
\label{lem:multinomial-local}
Let \(o_n\in\mathcal O\) with \(o_n\to o\in\mathcal O_+\).
Under \(o_n^{\otimes n}\), the empirical distribution
\(\widehat o_n\) satisfies
\[
\sqrt n(\widehat o_n-o_n)
\xrightarrow{d}
N_K\{0,\operatorname{diag}(o)-oo^\T\}.
\]
Fix a compact set \(\mathcal K\subset\mathcal O_+\)
and \(0<R<\infty\).
For \(r\in\mathcal K\), consider perturbation vectors
\(a,b\in\mathcal H\) with
\(\max(\|a\|_2,\|b\|_2)\le R\).
Then, uniformly over such \(r,a,b\), as \(n\to\infty\),
\begin{equation}
2nD_{\mathrm{KL}}(r+n^{-1/2}a\Vert r+n^{-1/2}b)
=\|a-b\|_r^2+O(n^{-1/2}).
\label{eq:face-kl-expansion}
\end{equation}
\end{lemma}

\begin{proof}
Let \(V_{n,i}=(\ind\{Y_i=y_1\},\ldots,
\ind\{Y_i=y_K\})^\T\).
Under \(o_n^{\otimes n}\),
\[
\sqrt n(\widehat o_n-o_n)
=n^{-1/2}\sum_{i=1}^n(V_{n,i}-o_n)
\]
is a sum of independent centred random vectors
with total covariance matrix
\[
\operatorname{diag}(o_n)-o_no_n^\T
\longrightarrow\operatorname{diag}(o)-oo^\T.
\]
Since \(\|V_{n,i}-o_n\|_2\le2\), the Lindeberg
condition holds. The multivariate Lindeberg--Feller
theorem \citep[Proposition~2.27]{vandervaart1998asymptotic}
gives the stated convergence.

For \eqref{eq:face-kl-expansion}, let
\(f(t)=D_{\mathrm{KL}}(r+ta\Vert r+tb)\).
Direct differentiation gives
\[
f(0)=0,\qquad
f'(0)=\sum_{j=1}^K(a_j-b_j)=0,\qquad
f''(0)=\sum_{j=1}^K\frac{(a_j-b_j)^2}{r_j}
=\|a-b\|_r^2,
\]
where \(f'(0)=0\) follows from \(a,b\in\mathcal H\).
By compactness,
\(\kappa=\min_{r\in\mathcal K,\,j}r_j>0\).
For \(0\le t\le\kappa/(2R)\), all coordinates of
\(r+ta\) and \(r+tb\) are at least \(\kappa/2\).
Together with the bounds on \(a\) and \(b\), this
ensures that \(f'''(t)\) is uniformly bounded.
Taylor's theorem then gives
\[
f(n^{-1/2})
=\frac{1}{2n}\|a-b\|_r^2+O(n^{-3/2})
\]
uniformly over the specified \(r,a,b\).
Multiplying by \(2n\) proves
\eqref{eq:face-kl-expansion}.
\end{proof}

Let \(G\) denote the Gaussian limit in
Lemma~\ref{lem:multinomial-local}.
The likelihood-ratio proofs in
Appendices~\ref{app:observable-chi-square-proof}
and~\ref{proof:uniform-lrt-face} use the distribution
of the squared distance from \(G\) to a linear
subspace under the Fisher norm.
The bootstrap proof in
Appendix~\ref{app:proof-refitted-coverage}
uses the decomposition \(G=RU\) into independent
length \(R\) and direction \(U\).

\begin{lemma}
\label{lem:fisher-gaussian}
Let \(r\in\mathcal O_+\) and
\(G\sim N_K\{0,\operatorname{diag}(r)-rr^\T\}\).
Then \(G\in\mathcal H\) almost surely, and its
coordinates in any Fisher-orthonormal basis of
\(\mathcal H\) are independent standard normals.
For every \(\ell\)-dimensional linear subspace
\(L\subseteq\mathcal H\), with \(0\le\ell<K-1\),
\[
\inf_{\tau\in L}\|G-\tau\|_r^2
\sim\chi^2_{K-1-\ell}.
\]
Moreover, \(G=RU\), where
\(R=\|G\|_r\sim\chi_{K-1}\) and
\(U=G/R\) is independent of \(R\) and uniformly
distributed on the unit sphere of \(\mathcal H\)
with respect to the Fisher inner product.
\end{lemma}

\begin{proof}
The sum of the coordinates of \(G\) has mean
and variance zero, so \(G\in\mathcal H\) almost surely.
For any \(u,v\in\mathcal H\),
\[
\operatorname{cov}
(\langle G,u\rangle_r,\langle G,v\rangle_r)
=
\sum_{j=1}^K\frac{u_jv_j}{r_j}
-\Bigl(\sum_{j=1}^K u_j\Bigr)
 \Bigl(\sum_{j=1}^K v_j\Bigr)
=\langle u,v\rangle_r.
\]
Since \(G\) is Gaussian, its coordinates in any
Fisher-orthonormal basis of \(\mathcal H\) are
jointly Gaussian with mean zero and covariance
matrix \(I_{K-1}\), and hence are independent
standard normals.

Choose such a basis \(e_1,\ldots,e_{K-1}\) so that
\(e_1,\ldots,e_\ell\) span \(L\).
The squared distance from \(G\) to \(L\) under
the Fisher norm is then
\[
\inf_{\tau\in L}\|G-\tau\|_r^2
=
\sum_{j=\ell+1}^{K-1}\langle G,e_j\rangle_r^2
\sim\chi^2_{K-1-\ell}.
\]

Finally,
\[
R^2=\|G\|_r^2
=\sum_{j=1}^{K-1}\langle G,e_j\rangle_r^2
\sim\chi^2_{K-1}.
\]
Hence \(R>0\) almost surely.
By spherical symmetry of the standard normal
distribution in \(\mathbb R^{K-1}\),
\(R\) and \(U=G/R\) are independent, and the
coordinates of \(U\) in this basis are jointly
uniform on the Euclidean unit sphere in
\(\mathbb R^{K-1}\).
\end{proof}

\subsection{Semialgebraicity of MCAR and outcome independence}
\label{app:semialgebraicity}

We verify that the MCAR and strong outcome-independent
(OI) MNAR models are semialgebraic, as required by
Proposition~3 of the main article.
We also show that their observable images are closed,
so the geometric conditions in Assumptions~1 and~2
of the main article can be verified directly on
these images.

For \(p\in\mathcal R\), MCAR requires \(X\perp Z\),
which is equivalent to
\[
p(x,z)=p_X(x)p_Z(z),
\qquad x\in\mathcal X,\quad z\in\mathcal Z.
\]
For OI, recall that
\(\mathcal Z\subseteq\{1\}\times\{0,1\}^{d-1}\).
Write \(p(x_1,u,z)=p((x_1,u),z)\), where
\(u\in\mathcal X_{-1}=\prod_{j=2}^d\mathcal X_j\).
Since \(Z_1=1\), the condition
\(X_1\perp Z_{-1}\mid X_{-1}\) is equivalent to
\[
p(x_1,u,z)p_{X_{-1}}(u)
=p_X(x_1,u)p_{X_{-1},Z}(u,z)
\]
for all \(x_1\in\mathcal X_1\),
\(u\in\mathcal X_{-1}\) and \(z\in\mathcal Z\).
When \(p_{X_{-1}}(u)=0\), both sides vanish
automatically.
Since all marginal probabilities are linear functions
of \(p\), these polynomial equations define closed
semialgebraic subsets of \(\mathcal R\).

The linearity of \(T\) and the Tarski--Seidenberg theorem
\citep[Theorem~2.2.1]{bochnak1998real}
imply that their observable images are semialgebraic.
Moreover, both models are compact as closed subsets
of the compact simplex \(\mathcal R\).
Then their images under the continuous map \(T\) are compact and hence closed.
Consequently,
\[
T(\mathcal M_A)=\overline{T(\mathcal M_A)},
\qquad A\in\{\mathrm{MCAR},\mathrm{OI}\}.
\]

\subsection{Proof of Proposition 3}
\label{app:observable-lrt-proof}

\begin{proof}
Let \(\mathcal M\) be nonempty and semialgebraic, and let
\(o_\star\in\overline{T(\mathcal M)}\cap\mathcal O_+\)
be the true observed-data distribution.
Under any \(o\in\mathcal O\), the vector of observed
counts \(n\widehat o_n\) follows a multinomial distribution
with parameters \(n\) and \(o\).
The full-data restriction \(\mathcal M\) restricts
\(o\) to \(T(\mathcal M)\).
We first show that replacing \(T(\mathcal M)\) by its
closure leaves the likelihood-ratio statistic unchanged.

By Lemma~\ref{lem:kl-projection}, a minimizer
\(\widetilde o_n\) of
\(D_{\mathrm{KL}}(\widehat o_n\Vert o)\) over
\(o\in\overline{T(\mathcal M)}\) exists for every sample,
and every choice of \(\widetilde o_n\) converges almost
surely to \(o_\star\).
The multinomial likelihood
\(L_n(o)=\prod_{i=1}^n o(Y_i)\) satisfies
\[
\frac{L_n(o)}{L_n(\widehat o_n)}
=\exp\{-nD_{\mathrm{KL}}(\widehat o_n\Vert o)\},
\]
with \(\exp(-\infty)=0\).
Since \(L_n\) is continuous and \(T(\mathcal M)\)
is dense in \(\overline{T(\mathcal M)}\),
\[
\sup_{p\in\mathcal M}L_n\{T(p)\}
=\max_{o\in\overline{T(\mathcal M)}}L_n(o)
=L_n(\widetilde o_n).
\]
Consequently,
\[
\Lambda_n(\mathcal M)
=2n\inf_{p\in\mathcal M}
D_{\mathrm{KL}}\{\widehat o_n\Vert T(p)\}
=2nD_{\mathrm{KL}}(\widehat o_n\Vert\widetilde o_n).
\]

To derive the limiting distribution, we apply
\citet[Theorem~2.6]{drton2009likelihood}.
This requires regularity of the unrestricted multinomial
model at \(o_\star\), Chernoff regularity of the null set
\(\overline{T(\mathcal M)}\) at \(o_\star\), and
consistency of the constrained MLE.
We have already established the last condition.

We first verify the regularity of the unrestricted
multinomial model
\citep[Definition~2.1]{drton2009likelihood}.
Since the probabilities sum to one, we use
\(k=K-1\) free coordinates
\(\theta=(o_1,\ldots,o_k)^\T\), with
\[
o_\theta
=\left(\theta_1,\ldots,\theta_k,
1-\sum_{j=1}^k\theta_j\right)^\T.
\]
Write \(\theta_\star=(o_{\star,1},\ldots,o_{\star,k})^\T\).
To keep all probabilities bounded away from zero,
set \(c=\frac12\min_j o_{\star,j}>0\) and define
\[
\Theta_c
=\{\theta\in\mathbb R^k:
o_\theta(y_j)\geq c,\ j=1,\ldots,K\},
\qquad
\Theta_0
=\{\theta\in\Theta_c:
o_\theta\in\overline{T(\mathcal M)}\}.
\]
Here \(\Theta_c\) and \(\Theta_0\) are the parameter
spaces of the unrestricted and null models, respectively,
after imposing this lower bound.
Since \(o_{\star,j}\geq2c\) for every \(j\),
\(\theta_\star\) is an interior point of \(\Theta_c\).
Both the unrestricted MLE \(\widehat o_n\) and the
constrained MLE \(\widetilde o_n\) converge almost surely
to \(o_\star\), by the strong law and
Lemma~\ref{lem:kl-projection}, respectively.
Their corresponding parameters therefore belong to
\(\Theta_c\) eventually almost surely.
Hence both MLEs remain consistent, and the
likelihood-ratio statistic for testing \(\Theta_0\)
within \(\Theta_c\) eventually equals
\(\Lambda_n(\mathcal M)\) almost surely.

To verify differentiability in quadratic mean,
let \(b_j=\nabla_\theta o_\theta(y_j)\).
Then \(b_j\) is the \(j\)th standard basis vector
of \(\mathbb R^k\) for \(j\leq k\), and
\(b_K=-\mathbf1\).
Since the second derivative of the square-root
function is bounded on \([c,1]\), Taylor's theorem gives
\[
\sqrt{o_{\theta_\star+u}(y_j)}
=
\sqrt{o_{\star,j}}
+\frac{b_j^\T u}{2\sqrt{o_{\star,j}}}
+O(\|u\|_2^2)
\]
uniformly over \(j\) as \(u\to0\).
The sum of the squared remainders is
\(O(\|u\|_2^4)=o(\|u\|_2^2)\).
Thus the model is differentiable in quadratic mean,
with score \(\dot\ell_\star(y_j)=b_j/o_{\star,j}\)
and Fisher information matrix
\[
I_\star
=
\operatorname{diag}
(o_{\star,1}^{-1},\ldots,o_{\star,k}^{-1})
+o_{\star,K}^{-1}\mathbf1\mathbf1^\T,
\]
which is positive definite.

The log likelihood also satisfies the required
Lipschitz condition. For \(\theta,\eta\in\Theta_c\),
\[
|\log o_\theta(y_j)-\log o_\eta(y_j)|
\leq c^{-1}|b_j^\T(\theta-\eta)|
\leq\frac{\sqrt{k}}{c}\|\theta-\eta\|_2.
\]
The Lipschitz constant \(\sqrt{k}/c\) is independent
of \(y_j\) and hence square-integrable.
This completes the verification of regularity
for the unrestricted multinomial model.

We next verify Chernoff regularity of the null set
\(\Theta_0\).
As established in Section~3.4 of the main article,
the semialgebraicity of \(\mathcal M\) implies that
\(\overline{T(\mathcal M)}\) is semialgebraic.
Since \(\theta\mapsto o_\theta\) is affine and
\(\Theta_c\) is defined by linear inequalities,
\(\Theta_0\) is also semialgebraic and hence
Chernoff-regular at \(\theta_\star\)
\citep[Lemma~3.3]{drton2009likelihood}.

All the conditions of
\citet[Theorem~2.6]{drton2009likelihood}
are now satisfied, giving
\[
\Lambda_n(\mathcal M)
\xrightarrow{d}
\inf_{v\in\operatorname{Tan}(\Theta_0,\theta_\star)}
(W-v)^\T I_\star(W-v),
\qquad
W\sim N_k(0,I_\star^{-1}).
\]

Finally, we express this limiting distribution in
the original \(K\) probability coordinates.
Define the linear bijection \(J:\mathbb R^k\to\mathcal H\)
by
\[
Jv=\left(v_1,\ldots,v_k,-\sum_{j=1}^k v_j\right)^\T.
\]
Since \(\Theta_c\) contains a neighbourhood of
\(\theta_\star\) and
\(o_{\theta_\star+v}=o_\star+Jv\),
\[
J\operatorname{Tan}(\Theta_0,\theta_\star)
=\operatorname{Tan}(\overline{T(\mathcal M)},o_\star).
\]
Direct calculation gives
\[
I_\star^{-1}
=\operatorname{diag}(\theta_\star)
-\theta_\star\theta_\star^\T.
\]
Hence \(G=JW\) is centred Gaussian with covariance
\(JI_\star^{-1}J^\T
=\operatorname{diag}(o_\star)-o_\star o_\star^\T\),
and
\[
(W-v)^\T I_\star(W-v)
=\|G-Jv\|_{o_\star}^2.
\]
Substituting \(\tau=Jv\) yields
\[
\Lambda_n(\mathcal M)
\xrightarrow{d}
\inf_{\tau\in
\operatorname{Tan}(\overline{T(\mathcal M)},o_\star)}
\|G-\tau\|_{o_\star}^2
=Q_\star,
\]
as claimed.
\end{proof}

\subsection{Proof of Corollary 1}
\label{app:observable-chi-square-proof}

\begin{proof}
Fix \(o_\star\in\overline{T(\mathcal M)}\cap\mathcal O_+\).
By Assumption~1 of the main article, there exists
an \(\ell\)-dimensional linear subspace
\[
L_\star\subseteq
\operatorname{Tan}(\overline{T(\mathcal M)},o_\star)
\subseteq\mathcal H.
\]
Restricting the infimum in the definition of
\(Q_\star\) to \(L_\star\) gives
\begin{equation}
Q_\star
=
\inf_{\tau\in
\operatorname{Tan}(\overline{T(\mathcal M)},o_\star)}
\|G-\tau\|_{o_\star}^2
\leq
\inf_{\tau\in L_\star}\|G-\tau\|_{o_\star}^2
=:R_\star.
\label{eq:observable-chi-square-bound}
\end{equation}
By Lemma~\ref{lem:fisher-gaussian},
\(R_\star\sim\chi^2_{K-1-\ell}\).
Hence the distribution of \(Q_\star\) is
stochastically dominated by \(\chi^2_{K-1-\ell}\).

Let \(c_{\alpha,\ell}\) denote the
\((1-\alpha)\)-quantile of \(\chi^2_{K-1-\ell}\).
By Proposition~3 of the main article,
\(\Lambda_n(\mathcal M)\xrightarrow{d} Q_\star\).
Since \([c_{\alpha,\ell},\infty)\) is closed,
the Portmanteau theorem and
\eqref{eq:observable-chi-square-bound} give
\[
\begin{aligned}
\limsup_{n\to\infty}
P_{o_\star^{\otimes n}}
\{\Lambda_n(\mathcal M)>c_{\alpha,\ell}\}
&\leq P(Q_\star\geq c_{\alpha,\ell})\\
&\leq P(R_\star\geq c_{\alpha,\ell})
=\alpha.
\end{aligned}
\]
\end{proof}

\subsection{Proof of Lemma 1 and uniform quadratic approximation for MCAR and OI}
\label{app:mcar-oi-subspaces}
We first construct the linear subspaces in Lemma~1
of the main article. We then use the same constructions
to verify condition~(3) of Assumption~2 for uniform
calibration.

\begin{proof}
Fix \(A\in\{\mathrm{MCAR},\mathrm{OI}\}\).
To verify the subspace condition in Assumption~1
of the main article, take any
\(o_\star\in\overline{T(\mathcal M_A)}\cap\mathcal O_+\).
By Appendix~\ref{app:semialgebraicity},
\(T(\mathcal M_A)\) is closed, so
\(o_\star\in T(\mathcal M_A)\).
We can then choose \(p_\star\in\mathcal M_A\)
with \(T(p_\star)=o_\star\).

For each model, let \(\mathcal V\) denote the linear
space of perturbations specified below.
We construct a family \(p_v\in\mathcal M_A\)
for \(v\in\mathcal V\) sufficiently close to zero,
with \(p_0=p_\star\).
The map \(v\mapsto T(p_v)\) is polynomial,
so its derivative \(D_\star\) at zero is linear.
For every \(v\in\mathcal V\),
\[
D_\star v
=\left.\frac{d}{dt}T(p_{tv})\right|_{t=0}
=\lim_{t\downarrow0}
\frac{T(p_{tv})-o_\star}{t}.
\]
Since \(T(p_{tv})\in T(\mathcal M_A)\) for all
sufficiently small \(t>0\), this limit belongs to
the tangent cone by definition.
Hence the image of \(D_\star\) is a linear subspace
\[
L_\star=\{D_\star v:v\in\mathcal V\}
\subseteq\operatorname{Tan}(T(\mathcal M_A),o_\star).
\]
We show that \(v\) can be uniquely recovered from
\(\tau=D_\star v\), which implies that
\(\dim L_\star=\dim\mathcal V\).

\medskip
\noindent\textit{MCAR.}
Under MCAR,
\(p_\star(x,z)=p_{\star,X}(x)p_{\star,Z}(z)\).
Let \(\mathcal V\) be the linear space of pairs
\(v=(a,b)\) satisfying
\[
\sum_z a(z)=0,\qquad \sum_x b(x)=0,
\]
with \(b=0\) if \(\mathbf1\notin\mathcal Z\).
For \(v\in\mathcal V\), define
\[
p_v(x,z)
=\{p_{\star,X}(x)+b(x)\}
 \{p_{\star,Z}(z)+a(z)\}.
\]
Since \(o_\star\in\mathcal O_+\),
\(p_{\star,Z}(z)>0\) for every \(z\).
If \(\mathbf1\in\mathcal Z\), then
\[
o_\star(x,\mathbf1)
=p_{\star,X}(x)p_{\star,Z}(\mathbf1)>0
\]
also implies \(p_{\star,X}(x)>0\) for every \(x\).
Hence \(p_v\in\mathcal M_{\mathrm{MCAR}}\)
for sufficiently small \(v\).

Summing the observed derivative \(\tau=D_\star v\)
within each missingness pattern gives
\[
a(z)=\sum_{x_{\operatorname{obs}(z)}}
\tau(x_{\operatorname{obs}(z)},z).
\]
If \(\mathbf1\in\mathcal Z\), the complete cases
also give
\[
b(x)
=\frac{\tau(x,\mathbf1)
-p_{\star,X}(x)a(\mathbf1)}
{p_{\star,Z}(\mathbf1)}.
\]
Thus \(D_\star\) is injective.
Varying \(a\) alone gives a linear subspace of
dimension \(|\mathcal Z|-1\).
When \(\mathbf1\in\mathcal Z\), varying both factors
increases the dimension to
\[
\dim L_\star=\dim\mathcal V
=(|\mathcal Z|-1)+(|\mathcal X|-1)
=|\mathcal Z|+|\mathcal X|-2.
\]

\medskip
\noindent\textit{Outcome independence.}
Write \(x=(x_1,u)\), where \(u\in\mathcal X_{-1}\).
Group the observed records by their missingness
patterns and observed covariate values, excluding
\(X_1\). Each group is indexed by
\[
g=g(u,z)
=(x_{\operatorname{obs}(z)\setminus\{1\}},z).
\]
Since \(X_1\) is always observed, there are
\(K/|\mathcal X_1|\) groups.

Let \(q_\star(g)\) denote the probability of group
\(g\) and \(w_\star(u\mid g)\) the conditional
probability of the full covariate vector \(u\)
given this group. Write
\(s_\star(x_1\mid u)
=p_{\star,X_1\mid X_{-1}}(x_1\mid u)\),
choosing an arbitrary probability vector when
\(p_{\star,X_{-1}}(u)=0\).
Under OI,
\[
p_\star(x,z)
=s_\star(x_1\mid u)w_\star(u\mid g)q_\star(g).
\]

Let \(\mathcal V\) be the linear space of pairs
\(v=(a,b)\) satisfying
\[
\sum_g a(g)=0,\qquad
\sum_{x_1}b(x_1\mid u)=0
\quad\text{for every }u,
\]
with \(b=0\) if \(\mathbf1\notin\mathcal Z\).
We perturb the group probabilities and conditional
outcome distributions while keeping
\(w_\star(u\mid g)\) fixed. Define
\[
p_v(x,z)
=\{s_\star(x_1\mid u)+b(x_1\mid u)\}
 w_\star(u\mid g)
 \{q_\star(g)+a(g)\}.
\]
Since \(o_\star\in\mathcal O_+\),
\(q_\star(g)>0\) for every \(g\).
If \(\mathbf1\in\mathcal Z\), the complete-case
group \(g_u=(u,\mathbf1)\) determines \(u\), so
\[
s_\star(x_1\mid u)
=\frac{o_\star(x,\mathbf1)}{q_\star(g_u)}>0.
\]
Hence \(p_v\) remains a probability distribution
for sufficiently small \(v\), and its factorization
preserves OI.

Writing \(\tau(x_1,g)\) for the observed derivative
at outcome \(x_1\) in group \(g\), we recover
\[
a(g)=\sum_{x_1}\tau(x_1,g).
\]
If \(\mathbf1\in\mathcal Z\), we also recover
\[
b(x_1\mid u)
=\frac{\tau(x_1,g_u)
-s_\star(x_1\mid u)a(g_u)}
{q_\star(g_u)}.
\]
Thus \(D_\star\) is injective.
Varying \(a\) alone gives a linear subspace of
dimension \(K/|\mathcal X_1|-1\).
When \(\mathbf1\in\mathcal Z\), each conditional
outcome distribution contributes
\(|\mathcal X_1|-1\) additional free parameters,
giving
\[
\dim L_\star=\dim\mathcal V
=\frac{K}{|\mathcal X_1|}-1
+|\mathcal X_{-1}|(|\mathcal X_1|-1).
\]
This proves Lemma~1.
\end{proof}

\medskip
\noindent\textit{Uniform quadratic approximation.}
We now verify condition~(3) of Assumption~2 for
\(\mathcal C=T(\mathcal M_A)\), where
\(A\in\{\mathrm{MCAR},\mathrm{OI}\}\),
using the subspaces constructed above.
Recall from Appendix~\ref{app:semialgebraicity}
that both observable images are closed.
Fix a nonempty compact set
\(\mathcal K\subset\mathcal O_+\) and put
\(m_0=\min_{o\in\mathcal K,j}o_j>0\).

For every \(o_\star\in T(\mathcal M_A)\cap\mathcal K\),
we have \(p_{\star,Z}(z)\geq m_0\) for every \(z\)
under MCAR and \(q_\star(g)\geq m_0\) for every \(g\)
under OI, since each is a sum of observed probabilities.
If \(\mathbf1\in\mathcal Z\), we also have
\[
p_{\star,X}(x)
=\frac{o_\star(x,\mathbf1)}{p_{\star,Z}(\mathbf1)}
\geq m_0
\quad\text{under MCAR},
\]
and
\[
s_\star(x_1\mid u)
=\frac{o_\star(x,\mathbf1)}{q_\star(g_u)}
\geq m_0
\quad\text{under OI}.
\]
Hence \(p_v\in\mathcal M_A\) for every
\(v=(a,b)\in\mathcal V\) with \(\|v\|_2\leq m_0/2\).
The conditional probabilities \(w_\star(u\mid g)\)
remain fixed and may be zero.

Expanding \(p_v(x,z)\) in \(v=(a,b)\), the quadratic
terms are
\[
a(z)b(x)
\quad\text{under MCAR},\qquad
a(g)b(x_1\mid u)w_\star(u\mid g)
\quad\text{under OI}.
\]
Since \(0\leq w_\star(u\mid g)\leq1\), both terms
are bounded in absolute value by \(\|v\|_2^2/2\).
The linearity of \(T\) and finiteness of
\(\mathcal X\) and \(\mathcal Z\) therefore give
\[
\|T(p_v)-o_\star-D_\star v\|_2
\leq C\|v\|_2^2
\]
for some \(C>0\) independent of \(o_\star\).

To express this bound in terms of the observed
perturbation \(\tau=D_\star v\), we bound
\(\|v\|_2\) in terms of \(\|\tau\|_2\).
Each component of \(a\) is a sum of at most \(K\)
components of \(\tau\), so
\(\|a\|_\infty\leq\sqrt K\|\tau\|_2\).
When \(\mathbf1\in\mathcal Z\), the formulas for
recovering \(b(x)\) under MCAR and \(b(x_1\mid u)\)
under OI have denominators
\(p_{\star,Z}(\mathbf1)\) and \(q_\star(g_u)\),
respectively, both bounded below by \(m_0\).
Hence
\[
\|b\|_\infty
\leq\frac{1+\sqrt K}{m_0}\|\tau\|_2.
\]
When \(\mathbf1\notin\mathcal Z\), \(b=0\).
Since \(\mathcal V\) is finite-dimensional,
there exists \(C'>0\) independent of \(o_\star\)
such that
\[
\|v\|_2\leq C'\|\tau\|_2.
\]

Set \(\rho=m_0/(2C')\).
For every \(\tau\in L_\star\) with
\(\|\tau\|_2\leq\rho\), the corresponding
\(v\in\mathcal V\) satisfies \(\|v\|_2\leq m_0/2\),
so \(p_v\in\mathcal M_A\).
Therefore,
\[
\begin{aligned}
\operatorname{dist}_2(o_\star+\tau,\mathcal C)
&\leq\|o_\star+\tau-T(p_v)\|_2\\
&\leq C\|v\|_2^2\\
&\leq C(C')^2\|\tau\|_2^2.
\end{aligned}
\]
Since \(M=C(C')^2\) and \(\rho=m_0/(2C')\)
are independent of \(o_\star\), condition~(3)
holds uniformly over \(o_\star\in\mathcal C\cap\mathcal K\).
The same bound holds for every linear subspace
of \(L_\star\) of dimension \(\ell<K-1\).

\subsection{Proof of Theorem 2}
\label{proof:uniform-lrt-face}

\begin{proof}
We use the notation of Section~3.5 of the main article.
For each \(o_\star\in\mathcal C\cap\mathcal K\),
let \(L_\star\subseteq\mathcal H\) be an
\(\ell\)-dimensional linear subspace satisfying
condition~(3) of Assumption~2.
Write \(G_n=\sqrt n(\widehat o_n-o_\star)\) and
\(\|\cdot\|_\star=\|\cdot\|_{o_\star}\).
Let \(\widehat\tau_n\) be the orthogonal projection
of \(G_n\) onto \(L_\star\) under the Fisher inner
product, and define
\[
R_{n,\star}
=\inf_{\tau\in L_\star}\|G_n-\tau\|_\star^2
=\|G_n-\widehat\tau_n\|_\star^2.
\]
Following the subspace comparison of
\citet[Section~4.2]{drton2009likelihood},
we first bound \(\Lambda_n(\mathcal C)\) by
\(R_{n,\star}\) up to a uniformly negligible error.
We then establish a uniform chi-square approximation
for \(R_{n,\star}\).

\medskip
\noindent\textit{Comparison with \(R_{n,\star}\).}
Since \(\mathcal K\) is a compact subset of
\(\mathcal O_+\),
\begin{equation}
m:=\min_{o\in\mathcal K,\,1\leq j\leq K}o_j>0.
\label{eq:face-positive-bound}
\end{equation}
Since \(m\leq o_{\star,j}\leq1\) and orthogonal
projection does not increase the Fisher norm,
\begin{equation}
\|\widehat\tau_n\|_2^2
\leq\|\widehat\tau_n\|_\star^2
\leq\|G_n\|_\star^2
\leq m^{-1}\|G_n\|_2^2.
\label{eq:face-projection-bound}
\end{equation}

Fix \(R>0\) and consider the event
\(\{\|G_n\|_2\leq R\}\).
By \eqref{eq:face-projection-bound},
\[
n^{-1/2}\|\widehat\tau_n\|_2
\leq\frac{R}{\sqrt{mn}}\leq\rho
\]
for all sufficiently large \(n\).
The point \(o_\star+n^{-1/2}\widehat\tau_n\)
need not belong to \(\mathcal C\).
Choose \(o_n'\in\mathcal C\) to minimize its
Euclidean distance to this point.
Such a minimizer exists by compactness of
\(\mathcal C\).
Condition~(3) of Assumption~2 gives
\begin{equation}
\|o_n'-o_\star-n^{-1/2}\widehat\tau_n\|_2
\leq\frac{M}{n}\|\widehat\tau_n\|_2^2
\leq\frac{MR^2}{mn}.
\label{eq:face-approximating-law}
\end{equation}

Put \(b_n=\sqrt n(o_n'-o_\star)\).
By \eqref{eq:face-approximating-law},
\[
\|b_n-\widehat\tau_n\|_\star
\leq m^{-1/2}\|b_n-\widehat\tau_n\|_2
\leq\frac{MR^2}{m^{3/2}\sqrt n}.
\]
Thus \(G_n\) and \(b_n\) are uniformly bounded
on the specified event.
Applying \eqref{eq:face-kl-expansion} in
Lemma~\ref{lem:multinomial-local} with
\(r=o_\star\), \(a=G_n\) and \(b=b_n\) gives
\[
2nD_{\mathrm{KL}}(\widehat o_n\Vert o_n')
=\|G_n-b_n\|_\star^2+O(n^{-1/2}).
\]
Since \(R_{n,\star}^{1/2}\leq\|G_n\|_\star
\leq R/\sqrt m\), the triangle inequality gives
\[
\|G_n-b_n\|_\star^2
\leq
\left(
R_{n,\star}^{1/2}
+\frac{MR^2}{m^{3/2}\sqrt n}
\right)^2
=R_{n,\star}+O(n^{-1/2}).
\]
Both remainder bounds are uniform over
\(o_\star\in\mathcal C\cap\mathcal K\).
Since \(o_n'\in\mathcal C\),
\[
\Lambda_n(\mathcal C)
\leq2nD_{\mathrm{KL}}(\widehat o_n\Vert o_n')
\leq R_{n,\star}+\frac{C_R}{\sqrt n},
\]
where \(C_R<\infty\) is independent of
\(o_\star\) and \(n\).

By \eqref{eq:face-tv-second-moment},
\[
E_{o_\star^{\otimes n}}\|G_n\|_2^2
=1-\|o_\star\|_2^2\leq1.
\]
For any \(\varepsilon>0\) and sufficiently large
\(n\) such that \(C_R/\sqrt n\leq\varepsilon\),
Markov's inequality therefore gives
\[
\begin{aligned}
&\sup_{o_\star\in\mathcal C\cap\mathcal K}
P_{o_\star^{\otimes n}}
\{\Lambda_n(\mathcal C)>R_{n,\star}+\varepsilon\}\\
&\qquad\leq
\sup_{o_\star\in\mathcal C\cap\mathcal K}
P_{o_\star^{\otimes n}}(\|G_n\|_2>R)
\leq R^{-2}.
\end{aligned}
\]
Letting \(n\to\infty\) and then \(R\to\infty\)
yields
\begin{equation}
\sup_{o_\star\in\mathcal C\cap\mathcal K}
P_{o_\star^{\otimes n}}
\{\Lambda_n(\mathcal C)>R_{n,\star}+\varepsilon\}
\longrightarrow0.
\label{eq:lrt-face-comparison}
\end{equation}

\medskip
\noindent\textit{Uniform chi-square approximation.}
Put \(\nu=K-1-\ell\).
We show that, for every \(t>0\),
\[
\sup_{o_\star\in\mathcal C\cap\mathcal K}
\left|
P_{o_\star^{\otimes n}}(R_{n,\star}>t)
-P(\chi^2_\nu>t)
\right|
\longrightarrow0.
\]
Suppose otherwise. Then, for some \(t>0\) and
\(\delta>0\), there exists a subsequence along
which we can choose
\(o_{\star,n}\in\mathcal C\cap\mathcal K\)
such that
\[
\left|
P_{o_{\star,n}^{\otimes n}}(R_{n,\star}>t)
-P(\chi^2_\nu>t)
\right|\geq\delta,
\]
where \(G_n\) and \(R_{n,\star}\) are evaluated
at \(o_{\star,n}\).

Let \(L_{\star,n}\) denote the subspace chosen at
\(o_{\star,n}\), and let
\(e_{n,1},\ldots,e_{n,\nu}\) be a Fisher-orthonormal
basis of its orthogonal complement in \(\mathcal H\)
under \(\langle\cdot,\cdot\rangle_{o_{\star,n}}\).
Since \(G_n\in\mathcal H\),
\[
R_{n,\star}
=\sum_{j=1}^{\nu}
\langle G_n,e_{n,j}\rangle_{o_{\star,n}}^2.
\]
By compactness of \(\mathcal C\cap\mathcal K\)
and the bounds
\(\|e_{n,j}\|_2\leq\|e_{n,j}\|_{o_{\star,n}}=1\),
we may pass to a further subsequence such that
\[
o_{\star,n}\to o_\infty\in\mathcal C\cap\mathcal K,
\qquad
e_{n,j}\to e_j,\quad j=1,\ldots,\nu.
\]
Since \(o_\infty\in\mathcal O_+\),
the limiting vectors \(e_1,\ldots,e_\nu\) belong
to \(\mathcal H\) and remain orthonormal under
\(\langle\cdot,\cdot\rangle_{o_\infty}\).

By Lemma~\ref{lem:multinomial-local}, under
\(o_{\star,n}^{\otimes n}\),
\[
G_n\xrightarrow{d}
G\sim N_K\{0,\operatorname{diag}(o_\infty)
-o_\infty o_\infty^\T\}.
\]
The continuous mapping theorem
\citep[Theorem~2.3 and Lemma~2.8]
{vandervaart1998asymptotic}
and Lemma~\ref{lem:fisher-gaussian} give
\[
R_{n,\star}
\xrightarrow{d}
\sum_{j=1}^{\nu}
\langle G,e_j\rangle_{o_\infty}^2
\sim\chi^2_\nu.
\]
By continuity of the chi-square distribution,
this contradicts the lower bound \(\delta\),
establishing the uniform convergence.

Finally, for every \(0<\varepsilon<c_{\alpha,\ell}\),
\[
\{\Lambda_n(\mathcal C)>c_{\alpha,\ell}\}
\subseteq
\{\Lambda_n(\mathcal C)>R_{n,\star}+\varepsilon\}
\cup
\{R_{n,\star}>c_{\alpha,\ell}-\varepsilon\}.
\]
Combining \eqref{eq:lrt-face-comparison} with the
uniform chi-square approximation gives
\[
\limsup_{n\to\infty}
\sup_{o_\star\in\mathcal C\cap\mathcal K}
P_{o_\star^{\otimes n}}
\{\Lambda_n(\mathcal C)>c_{\alpha,\ell}\}
\leq
P\{\chi^2_{K-1-\ell}>
c_{\alpha,\ell}-\varepsilon\}.
\]
Letting \(\varepsilon\downarrow0\) proves
the bound~(4) of Theorem~2.
\end{proof}

\subsection{Proof of Corollary 2}
\label{proof:minimax-face}

\begin{proof}
We first prove the upper bound by showing that the
likelihood-ratio test satisfies both error bounds in
equation~(5) of the main article at separation
\(c_+n^{-1/2}\). Define
\[
\phi_n
=\ind\{\Lambda_n(\mathcal C)>c_{\alpha/2,\ell}\},
\qquad
c_+=\frac12\left\{
\sqrt{c_{\alpha/2,\ell}}
+\sqrt{\frac{K-1}{\beta}}
\right\}.
\]
By Theorem~2 of the main article,
\[
\limsup_{n\to\infty}
\sup_{o\in\mathcal C\cap\mathcal K}
E_{o^{\otimes n}}[\phi_n]
\le\alpha/2<\alpha.
\]
Hence the Type~I error is uniformly bounded by
\(\alpha\) for all sufficiently large \(n\).

To control the Type~II error, Pinsker's inequality gives
\[
\Lambda_n(\mathcal C)
\ge 4n\,d(\widehat o_n,\mathcal C)^2.
\]
For any \(o\in\mathcal K\) satisfying
\(d(o,\mathcal C)\ge c_+n^{-1/2}\),
the event \(\phi_n=0\) therefore implies
\[
\begin{aligned}
\rho_{\mathrm{TV}}(\widehat o_n,o)
&\ge d(o,\mathcal C)-d(\widehat o_n,\mathcal C)\\
&\ge \frac{c_+}{\sqrt n}
-\frac{\sqrt{c_{\alpha/2,\ell}}}{2\sqrt n}
=\frac12\sqrt{\frac{K-1}{n\beta}}.
\end{aligned}
\]
By Markov's inequality and
\eqref{eq:face-tv-second-moment},
\[
E_{o^{\otimes n}}[1-\phi_n]
\le
\frac{4n\beta}{K-1}
E_{o^{\otimes n}}
\left[\rho_{\mathrm{TV}}(\widehat o_n,o)^2\right]
\le\beta.
\]
This bound holds uniformly over all such \(o\), proving
\(\varepsilon_n^\star\le c_+n^{-1/2}\)
for all sufficiently large \(n\).

For the lower bound, we construct a null distribution
and an alternative whose distance from \(\mathcal C\)
is at least \(c_-n^{-1/2}\), but whose respective
\(n\)-sample distributions are sufficiently close that
no test can satisfy both error bounds.

Choose \(o_\star\in\mathcal C\) satisfying the additional
conditions of Corollary~2 in the main article.
Since \(o_\star\) is a limit of points in
\(\mathcal K\setminus\mathcal C\), we can choose
\(o'\in\mathcal K\setminus\mathcal C\) arbitrarily close
to \(o_\star\). Let \(o_0\) be a closest point in
\(\mathcal C\) to \(o'\) in Euclidean distance.
Such a point exists because \(\mathcal C\) is compact.
Since \(o_\star\in\mathcal C\),
\[
\|o_0-o_\star\|_2
\le \|o_0-o'\|_2+\|o'-o_\star\|_2
\le 2\|o'-o_\star\|_2.
\]
Because \(o_\star\) lies in the interior of
\(\mathcal K\) relative to
\(\operatorname{aff}(\mathcal O)\), choosing \(o'\)
sufficiently close to \(o_\star\) ensures that
\(o_0\in\mathcal C\cap\mathcal K\).

We construct alternatives along the line segment
from \(o_0\) to \(o'\). Set
\[
d_0=\|o'-o_0\|_2>0,
\qquad
o_t=o_0+\frac{t}{d_0}(o'-o_0),
\qquad 0\le t\le d_0.
\]
Convexity of \(\mathcal K\) gives \(o_t\in\mathcal K\).
Since \(o_0\) is a closest point in \(\mathcal C\)
to \(o'\),
\[
t=\|o_t-o_0\|_2
\ge \operatorname{dist}_2(o_t,\mathcal C)
\ge \operatorname{dist}_2(o',\mathcal C)
-\|o'-o_t\|_2
=t.
\]
Hence \(\operatorname{dist}_2(o_t,\mathcal C)=t\).
Using \(\|v\|_1\ge\|v\|_2\) for \(v\in\mathbb R^K\),
\eqref{eq:kl-quadratic-bound} and the uniform lower
bound \(m\) in \eqref{eq:face-positive-bound}, we obtain
\begin{equation}
\begin{aligned}
d(o_t,\mathcal C)
&=\frac12\inf_{q\in\mathcal C}\|o_t-q\|_1
\ge\frac12\operatorname{dist}_2(o_t,\mathcal C)
=\frac t2,\\
D_{\mathrm{KL}}(o_t\Vert o_0)
&\le\sum_{j=1}^K
\frac{(o_{t,j}-o_{0,j})^2}{o_{0,j}}
\le\frac{t^2}{m}.
\end{aligned}
\label{eq:face-lower-path-bounds}
\end{equation}

Choose \(h>0\) such that
\[
h<(1-\alpha-\beta)\sqrt{2m},
\qquad h/2<c_+,
\]
and set \(t_n=hn^{-1/2}\).
For all sufficiently large \(n\), \(t_n\le d_0\).
By \eqref{eq:multinomial-product-tv} and
\eqref{eq:face-lower-path-bounds},
\[
\rho_{\mathrm{TV}}
\bigl(o_{t_n}^{\otimes n},o_0^{\otimes n}\bigr)
\le\sqrt{\frac{nt_n^2}{2m}}
=\frac{h}{\sqrt{2m}}
<1-\alpha-\beta.
\]

Now consider any randomized test
\(\psi_n:\mathcal Y^n\to[0,1]\)
satisfying the Type~I error bound in equation~(5)
of the main article.
The two-point testing inequality
\citep[proof of Theorem~2.2, pp.~90--91]
{tsybakov2009introduction} gives
\[
\begin{aligned}
E_{o_{t_n}^{\otimes n}}[1-\psi_n]
&\ge 1-E_{o_0^{\otimes n}}[\psi_n]
-\rho_{\mathrm{TV}}
\bigl(o_{t_n}^{\otimes n},o_0^{\otimes n}\bigr)\\
&\ge 1-\alpha-\frac{h}{\sqrt{2m}}
>\beta.
\end{aligned}
\]
Indeed, the first inequality follows by summing
\[
\psi_n f_0+(1-\psi_n)f_1
\ge\min(f_0,f_1)
\]
over \(\mathcal Y^n\), where \(f_0\) and \(f_1\)
are the probability mass functions of
\(o_0^{\otimes n}\) and \(o_{t_n}^{\otimes n}\),
respectively.

By \eqref{eq:face-lower-path-bounds},
\(d(o_{t_n},\mathcal C)\ge(h/2)n^{-1/2}\).
Consequently, no test can satisfy both error bounds
at separation \((h/2)n^{-1/2}\) or any smaller
separation. Taking \(c_-=h/2<c_+\) gives
\[
\varepsilon_n^\star\ge c_-n^{-1/2},
\]
which completes the proof.
\end{proof}

\section{Convex selections from observation preimages}
\phantomsection
\label{app:convex-selections}

\subsection{Proof of Theorem 3}

\begin{proof}
Fix \(o\in\mathcal O_+\). The set \(T^{-1}(o)\)
is nonempty, since it contains the distribution
\[
p(x,z)
=
\frac{o(x_{\obs(z)},z)}
{|\mathcal X_{\mis(z)}|}.
\]
It is compact and convex because \(T\) is linear
and \(\mathcal R\) is a finite-dimensional probability
simplex. For every \(p\in T^{-1}(o)\),
\[
p_Z(z)=o_Z(z)>0,
\qquad
p_{X\mid Z}(x\mid z)=\frac{p(x,z)}{o_Z(z)}.
\]
Hence the MPD criterion in equation~(6) of the main
article is a continuous convex quadratic function
on \(T^{-1}(o)\) and attains its minimum.

To establish strict convexity, we show that equality
in the convexity inequality is possible only when
the two distributions coincide.
For \(p^0,p^1\in T^{-1}(o)\), define
\[
h_z(x)
=
p^0_{X\mid Z}(x\mid z)
-
p^1_{X\mid Z}(x\mid z).
\]
Since both distributions have marginal \(o_Z\),
for every \(t\in(0,1)\),
\[
\begin{aligned}
&t\Phi_{\mathrm{MPD}}(p^0)
+(1-t)\Phi_{\mathrm{MPD}}(p^1)
-\Phi_{\mathrm{MPD}}\{tp^0+(1-t)p^1\}\\
&\qquad=
\frac{t(1-t)}{2}
\sum_{\{z,z'\}\in\mathcal E}
\sum_{x\in\mathcal X}
\{h_z(x)-h_{z'}(x)\}^2.
\end{aligned}
\]
If the right-hand side is zero, then
\(h_z(x)=h_{z'}(x)\) for every
\(\{z,z'\}\in\mathcal E\) and \(x\in\mathcal X\).
By connectivity of \(G_{\mathrm{MPD}}\),
\[
h_z(x)=h_{\mathbf1}(x)
\qquad\text{for every }z\in\mathcal Z,\ x\in\mathcal X.
\]
The complete-case probabilities are fixed by \(o\),
so
\[
p^0(x,\mathbf1)=p^1(x,\mathbf1)=o(x,\mathbf1).
\]
Hence \(h_{\mathbf1}(x)=0\), and consequently
\(h_z(x)=0\) for every \(z,x\).
Together with \(p_Z^0=p_Z^1=o_Z\), this gives
\(p^0=p^1\).
Therefore, \(\Phi_{\mathrm{MPD}}\) is strictly convex
on \(T^{-1}(o)\) and has a unique minimizer
\(p^{\mathrm{MPD},o}\).

Finally, since \(T(p^{\mathrm{MPD},q})=q\)
for every \(q\in\mathcal O_+\),
\[
T^{-1}(o)\cap
\{p^{\mathrm{MPD},q}:q\in\mathcal O_+\}
=
\{p^{\mathrm{MPD},o}\}
\qquad\text{for every }o\in\mathcal O_+.
\]
Thus the MPD class is NPS over \(\mathcal O_+\).
\end{proof}

\subsection{Proof of Proposition 4}
\label{app:proof-mpd-continuity}

\begin{proof}
Fix \(o\in\mathcal O_+\) and let
\(o_n\in\mathcal O_+\) converge to \(o\).
Write \(p^\star=p^{\mathrm{MPD},o}\) and
\(p_n^\star=p^{\mathrm{MPD},o_n}\).
Since \(p^\star\) need not belong to \(T^{-1}(o_n)\),
we construct a sequence \(q_n\in T^{-1}(o_n)\)
converging to \(p^\star\) to exploit the optimality
of \(p_n^\star\) over \(T^{-1}(o_n)\).
Define
\[
q_n(x,z)
=
o_n(x_{\obs(z)},z)
\frac{p^\star(x,z)}
{o(x_{\obs(z)},z)}.
\]
This construction preserves the conditional
distribution of \(X_{\mis(z)}\) given
\(X_{\obs(z)}\) and \(Z=z\) under \(p^\star\).
Summing over the missing coordinates gives
\(T(q_n)=o_n\), and \(o_n\to o\) implies
\(q_n\to p^\star\).

Since \(\mathcal R\) is compact, it suffices to show
that every convergent subsequence of \(p_n^\star\)
has limit \(p^\star\).
Let \(p_{n_k}^\star\to\bar p\).
Continuity of \(T\) gives \(T(\bar p)=o\).
Since \(\bar p_Z=p_Z^\star=o_Z\) and
\(o_Z(z)>0\) for every \(z\), the MPD criterion
is continuous at both \(\bar p\) and \(p^\star\).
By optimality of \(p_{n_k}^\star\),
\[
\begin{aligned}
\Phi_{\mathrm{MPD}}(\bar p)
&=\lim_{k\to\infty}
\Phi_{\mathrm{MPD}}(p_{n_k}^\star)\\
&\leq\lim_{k\to\infty}
\Phi_{\mathrm{MPD}}(q_{n_k})
=\Phi_{\mathrm{MPD}}(p^\star).
\end{aligned}
\]
By Theorem~3 of the main article, \(p^\star\)
is the unique minimizer over \(T^{-1}(o)\).
Hence \(\bar p=p^\star\), proving that
\(p_n^\star\to p^\star\) and therefore that
\(s_{\mathrm{MPD}}\) is continuous.

By the strong law of large numbers,
\(\widehat o_n\to o_\star\) almost surely.
Since \(o_\star\in\mathcal O_+\),
\(\widehat o_n\in\mathcal O_+\) for all sufficiently
large \(n\), almost surely.
Continuity of the MPD selection therefore gives
\[
p^{\mathrm{MPD},\widehat o_n}
\longrightarrow p^{\mathrm{MPD},o_\star}
\qquad\text{almost surely}.
\]
\end{proof}
\subsection{Patternwise generalized Kullback--Leibler projection}
\label{app:sequential-convex}

We prove the minimization result in Section~4.2
of the main article, using the notation introduced
there. For the generalized Kullback--Leibler
divergence \(D\), we adopt the standard conventions
\(0\log(0/r)=0\) for \(r\geq0\) and
\(q\log(q/0)=+\infty\) for \(q>0\).
\begin{lemma}
\label{lem:patternwise-kl}
For \(o\in\mathcal O\), \(z\in\mathcal Z\), and
\(r_z:\mathcal X\to(0,\infty)\), define
\[
q^\star(x)
=
o(x_{\obs(z)},z)
\frac{r_z(x)}
{\displaystyle
\sum_{x':x'_{\obs(z)}=x_{\obs(z)}}r_z(x')}.
\]
Then \(q^\star\in\mathcal F_z(o)\), and for every
\(q\in\mathcal F_z(o)\),
\begin{equation}
D(q\Vert r_z)
=
D(q\Vert q^\star)+D(q^\star\Vert r_z).
\label{eq:patternwise-kl-decomposition}
\end{equation}
Consequently, \(q^\star\) is the unique minimizer
of \(D(\cdot\Vert r_z)\) over \(\mathcal F_z(o)\).
\end{lemma}

\begin{proof}
Summing \(q^\star(x)\) over the missing coordinates
gives \(o(x_{\obs(z)},z)\), so
\(q^\star\in\mathcal F_z(o)\).

Fix \(q\in\mathcal F_z(o)\).
Since \(q\) and \(q^\star\) reproduce the same
observed-data probabilities under pattern \(z\),
\[
\sum_{x_{\mis(z)}}\{q(x)-q^\star(x)\}=0
\]
for every \(x_{\obs(z)}\).
Moreover, whenever \(o(x_{\obs(z)},z)>0\),
the ratio
\[
\frac{q^\star(x)}{r_z(x)}
=
\frac{o(x_{\obs(z)},z)}
{\displaystyle
\sum_{x':x'_{\obs(z)}=x_{\obs(z)}}r_z(x')}
\]
depends only on \(x_{\obs(z)}\).
When \(o(x_{\obs(z)},z)=0\), both \(q(x)\)
and \(q^\star(x)\) are zero.

Expanding the three divergences and summing
first over the missing coordinates gives
\[
\begin{aligned}
&D(q\Vert r_z)-D(q^\star\Vert r_z)
-D(q\Vert q^\star)\\
&\qquad=
\sum_{x:o(x_{\obs(z)},z)>0}
\{q(x)-q^\star(x)\}
\log\frac{q^\star(x)}{r_z(x)}
=0.
\end{aligned}
\]
This proves \eqref{eq:patternwise-kl-decomposition}.
Since \(D(q\Vert q^\star)\geq0\), with equality
if and only if \(q=q^\star\), the minimizer
is unique.
\end{proof}
\subsection{Sadinle--Reiter construction}
\label{app:sadinle-reiter}

We express the construction of
\citet{sadinle2017itemwise} described in Section~3.3
of the main article as a sequence of generalized
Kullback--Leibler projections.

Fix \(o\in\mathcal O_+\) and suppose
\(\mathbf1\in\mathcal Z\).
Write \(z'\prec z\) if
\(\mis(z')\subset\mis(z)\).
Following \citet[Theorem~1]{sadinle2017itemwise},
process the patterns in increasing order of
\(|\mis(z)|\), defining
\begin{align*}
r_z^{\mathrm{SR}}(x)
&=
\exp\left\{
\sum_{\substack{z'\in\mathcal Z\\z'\prec z}}
\eta_{z'}(x_{\obs(z')})
\right\},\\
\eta_z(x_{\obs(z)})
&=
\log o(x_{\obs(z)},z)
-\log\sum_{x_{\mis(z)}}r_z^{\mathrm{SR}}(x),\\
p^{\mathrm{SR},o}(x,z)
&=
r_z^{\mathrm{SR}}(x)
\exp\{\eta_z(x_{\obs(z)})\}.
\end{align*}
For \(z=\mathbf1\), the empty sum gives
\(r_{\mathbf1}^{\mathrm{SR}}(x)=1\) and hence
\(p^{\mathrm{SR},o}(x,\mathbf1)=o(x,\mathbf1)\).

Each \(r_z^{\mathrm{SR}}\) is positive and depends
only on earlier patterns.
By Lemma~\ref{lem:patternwise-kl},
\(p^{\mathrm{SR},o}(\cdot,z)\) uniquely minimizes
\(D(\cdot\Vert r_z^{\mathrm{SR}})\) over
\(\mathcal F_z(o)\).
Hence the Sadinle--Reiter construction is a
sequential convex selection.

\subsection{Sensitivity extension of the Sadinle--Reiter construction}

For the sensitivity construction of
\citet[Section~7]{sadinle2017itemwise},
fix a function
\(\xi:\mathcal X\times\mathcal Z\to\mathbb R\).
Using the same pattern order as in Appendix~\ref{app:sadinle-reiter},
define recursively
\begin{align*}
r_z^\xi(x)
&=
\exp\left\{
\xi(x,z)+
\sum_{\substack{z'\in\mathcal Z\\z'\prec z}}
\eta_{z'}^\xi(x_{\obs(z')})
\right\},\\
\eta_z^\xi(x_{\obs(z)})
&=
\log o(x_{\obs(z)},z)
-\log\sum_{x_{\mis(z)}}r_z^\xi(x),\\
p^{\xi,o}(x,z)
&=
r_z^\xi(x)
\exp\{\eta_z^\xi(x_{\obs(z)})\}.
\end{align*}
The recursion includes the complete-case pattern,
for which \(p^{\xi,o}(x,\mathbf1)=o(x,\mathbf1)\).

By Lemma~\ref{lem:patternwise-kl},
\(p^{\xi,o}(\cdot,z)\) is the unique minimizer
of \(D(\cdot\Vert r_z^\xi)\) over
\(\mathcal F_z(o)\).
For every fixed \(\xi\), the resulting class
\(\{p^{\xi,o}:o\in\mathcal O_+\}\)
is NPS over \(\mathcal O_+\).
The choice \(\xi=0\) recovers the Sadinle--Reiter
construction.
Changing \(\xi\) can change the selected
full-data distribution while preserving the
observed-data distribution.

\subsection{Pattern-graph construction}
\label{app:pattern-graph}

A regular pattern graph \(G\) of
\citet{chen2022pattern} is a directed graph
on \(\mathcal Z\) with \(\mathbf1\) as its
only vertex without parents, satisfying
\[
z'\to z
\quad\Longrightarrow\quad
\obs(z)\subset\obs(z').
\]
Write \(\mathrm{pa}_G(z)\) for the parent set
of \(z\). For each incomplete pattern \(z\),
the identifying restriction is
\[
p(x_{\mis(z)}\mid x_{\obs(z)},Z=z)
=
p(x_{\mis(z)}\mid x_{\obs(z)},
Z\in\mathrm{pa}_G(z)).
\]

Fix \(o\in\mathcal O_+\) and set
\(p^{G,o}(x,\mathbf1)=o(x,\mathbf1)\).
Since \(G\) is acyclic, process each incomplete
pattern after its parents, defining
\begin{align*}
r_z^G(x)
&=
\sum_{z'\in\mathrm{pa}_G(z)}
p^{G,o}(x,z'),\\
p^{G,o}(x,z)
&=
o(x_{\obs(z)},z)
\frac{r_z^G(x)}
{\displaystyle\sum_{x_{\mis(z)}}r_z^G(x)}.
\end{align*}
Normalizing \(r_z^G\) over the missing coordinates
gives the conditional distribution on the
right-hand side of the identifying restriction.
Since \(o\in\mathcal O_+\), each \(r_z^G\) is
strictly positive by induction.
By Lemma~\ref{lem:patternwise-kl},
\(p^{G,o}(\cdot,z)\) uniquely minimizes
\(D(\cdot\Vert r_z^G)\) over \(\mathcal F_z(o)\).
Hence the pattern-graph construction of
\citet[Theorem~3]{chen2022pattern} is a
sequential convex selection.

Several classical identifying restrictions
correspond to particular choices of parent sets.
The complete-case restriction of
\citet{little1993pattern} takes
\(\mathrm{pa}_G(z)=\{\mathbf1\}\) for every
incomplete pattern
\citep[Example~4]{chen2022pattern}.
Under monotone missingness, the available-case
restriction \citep{molenberghs1998monotone}
uses all patterns with more observed variables
as parents, whereas the neighbouring-case
restriction \citep{thijs2002strategies}
uses the pattern with one additional observed
variable when successive observation levels
are present.
These choices are special cases of donor-based
identifying restrictions
\citep{chen2019nonparametric},
as discussed by
\citet[Remark~6]{chen2022pattern}.
\section{Bootstrap confidence sets}
\label{app:bootstrap-proofs}
\subsection{Proof of Theorem 4}
\label{app:proof-refitted-coverage}

\begin{proof}
We use the notation of Section~5.1 of the main
article. Let \(G\) be the centred Gaussian vector
in Proposition~3 of the main article, and define
\begin{equation}
W_\star=
\operatorname*{argmin}_{\tau\in
\operatorname{Tan}(\overline{T(\mathcal M)},o_\star)}
\|G-\tau\|_{o_\star}^2.
\label{eq:cone-projection}
\end{equation}
Lemma~\ref{lem:kl-projection} gives consistency of
the constrained MLE. The multinomial regularity
conditions verified in
Appendix~\ref{app:observable-lrt-proof} apply here,
and Assumption~4 of the main article gives
Chernoff regularity.
By \citet[Theorem~2.6 and Remark~2.9]{drton2009likelihood},
the minimizer in \eqref{eq:cone-projection} is
almost surely unique and
\begin{equation}
\sqrt n(\widetilde o_n-o_\star)
\xrightarrow{d}W_\star.
\label{eq:fit-cone-limit}
\end{equation}
By the continuous mapping theorem,
\[
\sqrt n\|\widetilde o_n-o_\star\|_\infty
\xrightarrow{d}\|W_\star\|_\infty.
\]
Define
\[
F_\star(t)=P(\|W_\star\|_\infty\le t),
\qquad
q_\alpha=\inf\{t\ge0:F_\star(t)\ge1-\alpha\}.
\]
By hypothesis, \(q_\alpha>0\).

We next show that the bootstrap statistic has
the same limiting distribution.
Let \(F_m\) denote the distribution function of
\(\sqrt m\|\widetilde o_m-o_\star\|_\infty\),
where \(\widetilde o_m\) is the constrained MLE
from \(m\) independent observations with law
\(o_\star\). Write
\[
F_{n,m}^*(t)
=
P^*\left\{
\sqrt m\|\widetilde o_m^*-\widetilde o_n\|_\infty
\le t
\right\}.
\]
By \eqref{eq:fit-cone-limit},
\eqref{eq:multinomial-product-tv} and
\(m/n\to0\),
\[
\begin{aligned}
a_n
&:=\sqrt m\|\widetilde o_n-o_\star\|_\infty
=O_P(\sqrt{m/n})=o_P(1),\\
b_n
&:=\rho_{\mathrm{TV}}
(\widetilde o_n^{\otimes m},o_\star^{\otimes m})\\
&\le
\sqrt{\frac m2}\,
\|\widetilde o_n-o_\star\|_{o_\star}
=O_P(\sqrt{m/n})=o_P(1).
\end{aligned}
\]
Changing the centre from \(o_\star\) to
\(\widetilde o_n\) changes the statistic by at
most \(a_n\), by the triangle inequality.
Since both samples are fitted using the same
map \(\Pi\), changing the sampling distribution
changes the probability of any event by at most
\(b_n\). Hence
\[
F_m(t-a_n)-b_n
\le F_{n,m}^*(t)
\le F_m(t+a_n)+b_n.
\]
Since \(m\to\infty\), \eqref{eq:fit-cone-limit}
and monotonicity of \(F_m\) give
\[
F_{n,m}^*(t)\xrightarrow{P}F_\star(t)
\]
at every continuity point of \(F_\star\).

To establish convergence of the bootstrap
quantile, we show that \(F_\star\) is continuous
and strictly increasing on \((0,\infty)\).
By Lemma~\ref{lem:fisher-gaussian},
\(G=RU\), where \(R\sim\chi_{K-1}\) is independent
of the direction \(U\).
Let \(w(g)\) denote the Fisher-metric projection
in \eqref{eq:cone-projection} with \(G\) replaced
by \(g\), whenever the projection is unique.
Since the tangent cone is closed under positive
scaling,
\[
\|W_\star\|_\infty=R\|w(U)\|_\infty
\qquad\text{almost surely}.
\]
Conditional on \(U\), this random variable is
either zero or has a strictly positive density
on \((0,\infty)\).
Since \(q_\alpha>0\), the latter case has positive
probability. Hence \(F_\star\) is continuous and
strictly increasing on \((0,\infty)\), giving
\[
F_\star(q_\alpha-\varepsilon)
<F_\star(q_\alpha)=1-\alpha
<F_\star(q_\alpha+\varepsilon)
\]
for every \(0<\varepsilon<q_\alpha\).
Convergence of \(F_{n,m}^*\) at these two
thresholds therefore implies
\[
\widetilde c_{n,m,\alpha}^*
\xrightarrow{P}q_\alpha.
\]

By Assumption~3 of the main article,
\(T^{-1}(o_\star)\cap\mathcal M\) contains
\(p_\star\) and is therefore nonempty.
The definitions of \(\mathcal P_{n,\mathcal M}\)
and \(\widetilde C_n\) give
\begin{equation}
\{T^{-1}(o_\star)\cap\mathcal M
\subseteq\mathcal P_{n,\mathcal M}\}
=
\{o_\star\in\widetilde C_n\}.
\label{eq:event-equivalence}
\end{equation}
By \eqref{eq:fit-cone-limit}, convergence of the
bootstrap quantile and continuity of \(F_\star\)
at \(q_\alpha\),
\[
\begin{aligned}
P_{o_\star^{\otimes n}}\{o_\star\in\widetilde C_n\}
&=
P_{o_\star^{\otimes n}}
\left\{
\sqrt n\|\widetilde o_n-o_\star\|_\infty
\le\widetilde c_{n,m,\alpha}^*
\right\}\\
&\longrightarrow F_\star(q_\alpha)=1-\alpha.
\end{aligned}
\]

Finally, consider the empirical bootstrap
distribution function based on \(B_n\)
conditionally independent replicates.
At \(t=q_\alpha\pm\varepsilon\), its conditional
expectation is \(F_{n,m}^*(t)\) and its conditional
variance is at most \(1/(4B_n)\).
If \(B_n\to\infty\), Chebyshev's inequality gives
convergence in probability to \(F_\star(t)\)
at both thresholds.
The same quantile argument therefore establishes
asymptotic coverage \(1-\alpha\) under the joint
law of the original and bootstrap samples.
\end{proof}

\noindent\textit{A sufficient condition for a positive
limiting quantile.}
Suppose that
\(\operatorname{Tan}(\overline{T(\mathcal M)},o_\star)\)
contains a line \(\{tv:t\in\mathbb R\}\)
for some \(v\ne0\).
If \(W_\star=0\), then \(t=0\) minimizes
\(\|G-tv\|_{o_\star}^2\), which implies
\(\langle G,v\rangle_{o_\star}=0\).
By Lemma~\ref{lem:fisher-gaussian},
\[
\langle G,v\rangle_{o_\star}
\sim N(0,\|v\|_{o_\star}^2).
\]
Since \(\|v\|_{o_\star}^2>0\), we have
\(P(W_\star=0)=0\).
Consequently, \(q_\alpha>0\) for every
\(0<\alpha<1\).
\subsection{Proof of Proposition 5}
\label{app:proof-selected-confidence}

\begin{proof}
Since \(T\{s_j(o)\}=o\) for every
\(o\in\mathcal O_0\), each selection \(s_j\)
is injective. By the definition of
\(\mathcal S_{n,j}\) and \(o_\star\in\mathcal O_0\),
\[
\{s_j(o_\star)\in\mathcal S_{n,j}\}
=
\{o_\star\in\widetilde C_n\},
\qquad j=1,\ldots,J.
\]
Therefore,
\[
\begin{aligned}
&P_{o_\star^{\otimes n}}
\left\{
s_j(o_\star)\in\mathcal S_{n,j}
\text{ for every }j=1,\ldots,J
\right\}\\
&\quad=
P_{o_\star^{\otimes n}}
\{o_\star\in\widetilde C_n\}
\longrightarrow 1-\alpha,
\end{aligned}
\]
where the convergence follows from
Theorem 4 of the main article.
\end{proof}

\subsection{Proof of Corollary 3}
\label{app:proof-ranges}

\begin{proof}
Since \(\mathcal M\) is compact, \(T\) is continuous
and \(\widetilde C_n\) is closed, both
\(T^{-1}(o_\star)\cap\mathcal M\) and
\(\mathcal P_{n,\mathcal M}\) are compact.
Hence each continuous functional \(\theta_\ell\)
attains its minimum and maximum on either set
whenever it is nonempty.

On \(\{o_\star\in\widetilde C_n\}\),
\(
T^{-1}(o_\star)\cap\mathcal M
\subseteq\mathcal P_{n,\mathcal M}.
\)
Since enlarging a set can only decrease the minimum
and increase the maximum of a functional,
\[
I_{\theta_\ell}
\{T^{-1}(o_\star)\cap\mathcal M\}
\subseteq
I_{\theta_\ell}(\mathcal P_{n,\mathcal M}),
\qquad \ell=1,\ldots,r.
\]
By Theorem~4 of the main article, these inclusions
hold simultaneously with asymptotic probability
at least \(1-\alpha\).
\end{proof}

\noindent\textit{Extension to bounded functionals.}
Under the conditions of Theorem~4 of the main
article, let
\(\theta_\ell:\mathcal D_\ell\to\mathbb R\)
be bounded, where
\[
T^{-1}(o_\star)\cap\mathcal M
\subseteq\mathcal D_\ell\subseteq\mathcal M,
\qquad \ell=1,\ldots,r.
\]
For nonempty \(A\subseteq\mathcal D_\ell\), define
\[
I_{\theta_\ell}(A)
=
\left[
\inf_{p\in A}\theta_\ell(p),
\sup_{p\in A}\theta_\ell(p)
\right],
\qquad
I_{\theta_\ell}(\varnothing)=\varnothing.
\]
The same argument gives simultaneous coverage
with asymptotic probability at least \(1-\alpha\)
when \(I_{\theta_\ell}(\mathcal P_{n,\mathcal M})\)
is replaced by
\(I_{\theta_\ell}(\mathcal P_{n,\mathcal M}
\cap\mathcal D_\ell)\).
Neither continuity of the functionals nor
compactness of \(\mathcal M\) is required.
\section{Technical details for the PISA analysis}
\phantomsection
\label{app:pisa-details}
This appendix provides theoretical and computational
details for the PISA analysis in Section 6 of the main
article. We denote the four patterns of
\(Z_{-1}=(Z_2,Z_3)\) by \(11,10,01,00\).

\subsection{The common-shift model}

We use the notation of Sections 6.1 and 6.2 of the
main article. The class \(\mathcal M_{\mathrm{shift}}\)
consists of full-data distributions satisfying
equation (7) of the main article for a common
\(\delta\in\mathbb R\) and all \(u,z\) with
\(p(X_{-1}=u,Z=z)>0\).
If \(p(X_{-1}=u,Z=\mathbf1)=0\), membership in
\(\mathcal M_{\mathrm{shift}}\) requires the existence
of a probability vector
\(o^{\mathrm{com}}_{X_1\mid X_{-1}}(\cdot\mid u)\)
satisfying equation (7) for every \(z\) with
\(p(X_{-1}=u,Z=z)>0\).

\begin{lemma}[Semialgebraicity and positive observed laws]
\label{lem:shift-semialgebraic}
The class \(\mathcal M_{\mathrm{shift}}\) is semialgebraic, and
\[
\overline{T(\mathcal M_{\mathrm{shift}})}
\cap\mathcal O_+
=
T(\mathcal M_{\mathrm{shift}})
\cap\mathcal O_+.
\]
\end{lemma}

\begin{proof}
Set \(t=e^{-\delta}>0\) and
\(p_{X_{-1},Z}(u,z)=\sum_{a=0}^2p(a,u,z)\).
Since \(t>0\) and each baseline vector
\(o^{\mathrm{com}}_{X_1\mid X_{-1}}(\cdot\mid u)\)
is a probability vector, the denominator in
equation (7) of the main article is strictly positive.
The common-shift restriction is therefore equivalent to
\[
p(x_1,u,z)
\sum_{a=0}^2
o^{\mathrm{com}}_{X_1\mid X_{-1}}(a\mid u)t^{m(z)a}
=
p_{X_{-1},Z}(u,z)
o^{\mathrm{com}}_{X_1\mid X_{-1}}(x_1\mid u)
t^{m(z)x_1}
\]
for every \(x_1,u,z\), including those with
\(p_{X_{-1},Z}(u,z)=0\).
For the complete-case pattern, \(m(\mathbf1)=0\), so
\[
p(x_1,u,\mathbf1)
=
p_{X_{-1},Z}(u,\mathbf1)
o^{\mathrm{com}}_{X_1\mid X_{-1}}(x_1\mid u).
\]
The complete-case equations determine the baseline
probabilities whenever
\(p_{X_{-1},Z}(u,\mathbf1)>0\)
and impose no constraint on the baseline probabilities
when \(p_{X_{-1},Z}(u,\mathbf1)=0\).
Together with \(t>0\) and the simplex constraints
on \(p\) and the baseline probability vectors,
the common-shift equations define a semialgebraic
set in the joint coordinates.
Projecting onto the coordinates of \(p\),
the Tarski--Seidenberg theorem
\citep[Theorem~2.2.1]{bochnak1998real}
implies that \(\mathcal M_{\mathrm{shift}}\)
is semialgebraic.

To establish the second assertion, let
\(p_n\in\mathcal M_{\mathrm{shift}}\) have shift
parameters \(\delta_n\) and suppose
\[
T(p_n)\longrightarrow o_\star\in\mathcal O_+.
\]
Strict positivity of \(o_\star\) ensures that, for all
sufficiently large \(n\), the complete-case conditional
score probabilities for every education pair and
\(p_n(X_1=a\mid Z_{-1}=00)\), \(a=0,2\),
are bounded below by a common \(\varepsilon>0\).

For \(Z_{-1}=00\), we have \(m(z)=2\).
The score-0 and score-2 terms in the denominator
of equation (7) give lower bounds
\(\varepsilon\) and
\(\varepsilon e^{-4\delta_n}\), respectively.
Averaging the resulting bounds on the conditional
score probabilities over the education pairs gives
\[
\begin{aligned}
\varepsilon
&\le p_n(X_1=2\mid Z_{-1}=00)
\le \varepsilon^{-1}e^{-4\delta_n},\\
\varepsilon
&\le p_n(X_1=0\mid Z_{-1}=00)
\le \varepsilon^{-1}e^{4\delta_n}.
\end{aligned}
\]
Consequently,
\[
|\delta_n|\le\frac12\log(1/\varepsilon).
\]

Since \(\mathcal R\) is compact and
\((\delta_n)\) is bounded, there exists a subsequence
along which \(p_n\to p\in\mathcal R\) and
\(\delta_n\to\delta\in\mathbb R\).
The complete-case baseline probabilities converge
to those determined by \(o_\star\), since
\(T(p_n)\to o_\star\in\mathcal O_+\).
Passing to the limit in the polynomial equations
gives \(p\in\mathcal M_{\mathrm{shift}}\).
By continuity of \(T\), \(T(p)=o_\star\).
Hence
\[
\overline{T(\mathcal M_{\mathrm{shift}})}
\cap\mathcal O_+
\subseteq T(\mathcal M_{\mathrm{shift}})
\cap\mathcal O_+.
\]
The reverse inclusion follows from
\(T(\mathcal M_{\mathrm{shift}})
\subseteq\overline{T(\mathcal M_{\mathrm{shift}})}\).
\end{proof}

\subsection{A linear subspace for the common-shift model}
\label{app:shift-subspace}

We verify Assumption 1 and condition (3) of
Assumption 2 of the main article for the
common-shift model.

\begin{lemma}
\label{lem:shift-tangent-subspace}
For every
\(o_\star\in
\overline{T(\mathcal M_{\mathrm{shift}})}
\cap\mathcal O_+\),
the tangent cone
\[
\operatorname{Tan}
(\overline{T(\mathcal M_{\mathrm{shift}})},o_\star)
\]
contains a 17-dimensional linear subspace.
\end{lemma}

\begin{proof}
By Lemma~\ref{lem:shift-semialgebraic}, choose
\(p\in\mathcal M_{\mathrm{shift}}\) with
\(T(p)=o_\star\).

The missingness pattern and observed parental
education values define nine groups, with four
under \(Z_{-1}=11\), two under each of
\(Z_{-1}=10,01\), and one under \(Z_{-1}=00\).
Within each incomplete group, fix the conditional
distribution of \(X_{-1}\) given that group
at its value under \(p\).

As in the OI construction in
Appendix~\ref{app:mcar-oi-subspaces},
the nine group probabilities contribute eight
free coordinates and the four complete-case
conditional score distributions contribute
another eight.
Together with the common shift parameter
\(\delta\), these define
\[
\theta=(\theta_1,\ldots,\theta_{16},\delta).
\]
Let \(p_\theta\in\mathcal M_{\mathrm{shift}}\)
denote the corresponding full-data distribution,
with \(p_{\theta_\star}=p\).
Since \(o_\star\in\mathcal O_+\), the group
probabilities and complete-case conditional
score probabilities are strictly positive.
Hence \(\theta\) varies in an open neighbourhood
of \(\theta_\star\) on which \(p_\theta\) is smooth.

The first sixteen coordinates are smooth functions
of \(T(p_\theta)\). To show that \(\delta\)
contributes an additional independent direction,
consider the observable conditional mean
\[
\mu(\theta)=E_{p_\theta}(X_1\mid Z_{-1}=00).
\]
Write \(w_u=p(X_{-1}=u\mid Z_{-1}=00)\).
Since the weights \(w_u\) are fixed and
\(m(z)=2\) for this pattern, differentiating
the exponential tilt in equation~(7) of the
main article gives
\[
\partial_\delta\mu(\theta_\star)
=
-2\sum_{u:w_u>0}w_u
\operatorname{Var}_p
(X_1\mid X_{-1}=u,Z_{-1}=00)
<0.
\]
The strict inequality follows because the
complete-case conditional score probabilities
are strictly positive and \(\delta\) is finite.

The map
\[
\theta\mapsto
(\theta_1,\ldots,\theta_{16},\mu(\theta))
\]
has a triangular Jacobian at \(\theta_\star\)
with diagonal entries
\(1,\ldots,1,\partial_\delta\mu(\theta_\star)\).
Since this map is a smooth function of
\(T(p_\theta)\), the chain rule implies that
\[
D_\star=
\left.D_\theta T(p_\theta)\right|_{\theta=\theta_\star}
\]
has rank 17.
For every \(v\in\mathbb R^{17}\), the path
\(T(p_{\theta_\star+tv})\) lies in
\(T(\mathcal M_{\mathrm{shift}})\) for sufficiently
small \(|t|\) and has derivative \(D_\star v\)
at \(t=0\). Hence
\[
L_\star
=\{D_\star v:v\in\mathbb R^{17}\}
\subseteq
\operatorname{Tan}
(\overline{T(\mathcal M_{\mathrm{shift}})},o_\star)
\]
is a 17-dimensional linear subspace.
\end{proof}

Since \(K=27\), Corollary 1 of the main article
gives the conservative \(\chi^2_9\) reference
used in Section 6.2, with
\(K-1-17=9\) degrees of freedom.

\medskip
\noindent\textit{Uniform quadratic approximation
for the common-shift model.}
Fix a compact set \(\mathcal K\subset\mathcal O_+\).
For
\(o_\star\in
\overline{T(\mathcal M_{\mathrm{shift}})}
\cap\mathcal K\),
the group probabilities and complete-case
conditional score probabilities are uniformly
bounded away from zero.
The proof of Lemma~\ref{lem:shift-semialgebraic}
also gives a uniform bound on \(|\delta|\).
The fixed conditional distributions of \(X_{-1}\)
within incomplete groups belong to compact
probability simplices, including their boundaries.

Consequently, the parameters lie in a compact
set on which \(T(p_\theta)\) has uniformly
bounded second derivatives in the seventeen
free coordinates. Since \(D_\star\) varies
continuously and has rank 17 throughout this
set, its smallest singular value is uniformly
bounded below by some \(c>0\).
Thus there exist common constants \(C,r>0\)
such that, for \(\|v\|_2\le r\),
\[
\|T(p_{\theta_\star+v})-o_\star-D_\star v\|_2
\le C\|v\|_2^2,
\qquad
\|D_\star v\|_2\ge c\|v\|_2,
\]
where \(r\) is chosen so that
\(p_{\theta_\star+v}\in\mathcal M_{\mathrm{shift}}\).

As in Appendix~\ref{app:mcar-oi-subspaces},
writing \(\tau=D_\star v\) gives
\[
\operatorname{dist}_2
(o_\star+\tau,
\overline{T(\mathcal M_{\mathrm{shift}})})
\le Cc^{-2}\|\tau\|_2^2,
\qquad
\tau\in L_\star,\quad \|\tau\|_2\le cr.
\]
This verifies condition (3) of Assumption 2
with \(M=Cc^{-2}\) and \(\rho=cr\).

\subsection{Likelihood fitting and test decisions}
\label{app:pisa-likelihood}

Under MCAR, we estimate \(p_Z(z)\) by its empirical
proportion and maximize the remaining concave
log-likelihood over \(p_X\) by EM.
Under OI and the common-shift model, we estimate
the nine group probabilities defined in
Appendix~\ref{app:shift-subspace} by their empirical
proportions. We optimize the complete-case
conditional score distributions, the conditional
distributions of \(X_{-1}\) within incomplete groups
and, for the common-shift model, \(\delta\),
using L-BFGS-B with multiple starting values.

The test decisions in Section~6.2 of the main
article can be verified without obtaining the exact
constrained maximum likelihood values.
Since \(\widehat o_n\in\mathcal O_+\), it suffices
to consider \(p\) with \(T(p)\in\mathcal O_+\),
as otherwise the KL divergence is infinite.

Let \(A=\{Z_{-1}=00\}\) and
\(B_u=\{X_{-1}=u,Z_{-1}=11\}\) for
\(u\in\{0,1\}^2\).
Write \(N_A,N_{B_u}\) for the corresponding
observed counts and \(\widehat r,\widehat s_u\)
for the empirical proportions of \(X_1=2\)
in these groups.
Under OI, the probabilities
\(r=p(X_1=2\mid A)\) and
\(s_u=p(X_1=2\mid B_u)\) satisfy
\[
r=
\sum_{u\in\{0,1\}^2}
p(X_{-1}=u\mid A)s_u.
\]
Hence \(r\geq s_u\) for at least one \(u\),
whereas \(\widehat r<\widehat s_u\) for every \(u\).
For any such \(u\), decomposing the observed-data
KL divergence by groups, combining score
categories \(0\) and \(1\), and applying
Pinsker's inequality give
\[
2nD_{\mathrm{KL}}(\widehat o_n\Vert T(p))
\geq
4\{N_A(\widehat r-r)^2+
N_{B_u}(\widehat s_u-s_u)^2\}.
\]
The right-hand side is minimized subject to
\(r\geq s_u\) at \(r=s_u\).
Minimizing also over \(u\) gives
\[
\Lambda_n(\mathcal M_{\mathrm{OI}})
\geq
\min_{u\in\{0,1\}^2}
\frac{4N_A N_{B_u}}{N_A+N_{B_u}}
(\widehat r-\widehat s_u)^2
>28.95.
\]
Since
\(\mathcal M_{\mathrm{MCAR}}\subseteq
\mathcal M_{\mathrm{OI}}\),
the same lower bound applies to MCAR.
It exceeds the 5\% critical values of both
\(\chi^2_{10}\) and \(\chi^2_{12}\), establishing
the rejection of OI and MCAR.

For the common-shift model, we construct a feasible
distribution
\(p^{\mathrm{rat}}\in\mathcal M_{\mathrm{shift}}\)
by approximating the fitted \(t=e^{-\delta}\),
the complete-case conditional score probabilities
and \(p_{X_{-1},Z}(u,z)\) by positive rational
numbers, preserving normalization and the fitted
marginal distribution of \(Z\).
Using \(\log x\leq x-1\), we obtain
\[
\begin{aligned}
\Lambda_n(\mathcal M_{\mathrm{shift}})
&\leq
2nD_{\mathrm{KL}}
(\widehat o_n\Vert T(p^{\mathrm{rat}}))\\
&\leq
2n\sum_{y\in\mathcal Y}
\frac{\{\widehat o_n(y)-T(p^{\mathrm{rat}})(y)\}^2}
{T(p^{\mathrm{rat}})(y)}
<8,
\end{aligned}
\]
where the last inequality is verified using exact
rational arithmetic.
This upper bound is below the 5\% critical value
of \(\chi^2_9\), establishing nonrejection of
the common-shift model.

The observed counts, numerical implementations
and verification scripts are provided in the
reproducibility materials.
These bounds establish the three test decisions
without certifying global optimality of the
likelihood fits or bootstrap refits.
\clearpage

\end{document}